\documentclass[reprint,nofootinbib,superscriptaddress,amsmath,amssymb,aps,prd]{revtex4-2}
\usepackage{amsmath,mathrsfs,amsbsy,color,graphicx,bm,amsthm,amsfonts}
\usepackage{bbm}
\usepackage{times}
\usepackage{units}
\usepackage{dcolumn}
\usepackage{epsfig}
\usepackage{epstopdf}
\usepackage[colorlinks,linkcolor=red,anchorcolor=green,citecolor=red,CJKbookmarks=True]{hyperref}
\usepackage{orcidlink}
\usepackage{braket}
\usepackage{amssymb}
\usepackage{txfonts}
\usepackage{enumitem}
\usepackage{multirow}
\usepackage{upgreek}

\newcommand{\GB}{G_{\rm GB}}
\newcommand{\EE}{E}
\newcommand{\dd}{\mathrm d}
\hypersetup{pdftitle={Gravitational perturbations of regular black holes in pure gravity},
pdfauthor={Wentao Liu, Yu-Xiao Liu},bookmarksopen=true,bookmarksopenlevel=1}

\begin{document}
\title{Gravitational perturbations of regular black holes in pure gravity}

\author{Wentao Liu\,\orcidlink{0009-0008-9257-8155}}
\email[]{liuwentao@lzu.edu.cn} 
\affiliation{Lanzhou Center for Theoretical Physics, Key Laboratory of Theoretical Physics of Gansu Province, 
Key Laboratory of Quantum Theory and Applications of MoE,
Gansu Provincial Research Center for Basic Disciplines of Quantum Physics, 
Lanzhou University, Lanzhou 730000, China}
\affiliation{Institute of Theoretical Physics $\&$ Research Center of Gravitation,
Lanzhou University, Lanzhou 730000, China}

\author{Yu-Xiao Liu\,\orcidlink{0000-0002-4117-4176}}
\email[Corresponding author: ]{liuyx@lzu.edu.cn} 
\affiliation{Lanzhou Center for Theoretical Physics, Key Laboratory of Theoretical Physics of Gansu Province, 
Key Laboratory of Quantum Theory and Applications of MoE, Gansu Provincial Research Center for Basic Disciplines of Quantum Physics, 
Lanzhou University, Lanzhou 730000, China}
\affiliation{Institute of Theoretical Physics $\&$ Research Center of Gravitation,
Lanzhou University, Lanzhou 730000, China}

\begin{abstract}
We construct a four-dimensional pure-gravity theory admitting exact regular vacuum black holes and establish their first exterior gravitational perturbation theory.
The action pairs a curvature-dependent Gauss--Bonnet coupling with the covariant sectional curvature of a nearby stationary two-plane.
Exactly at a finite core scale, the linearized equations reduce to one decoupled second-order master equation per parity, with no extra radiative degrees of freedom and with a shared multipole-dependent tortoise coordinate.
The vanishing-core limit recovers Einstein gravity, the Regge--Wheeler and Zerilli equations, and Schwarzschild isospectrality.
Cross-validated continued-fraction and matrix calculations show that the fundamental modes decay across the nonextremal range while strongly breaking isospectrality.
Higher-curvature couplings enter the parities asymmetrically and deform their potentials unequally, driving stronger odd-sector shifts and steep multipole growth.
The spectra also exhibit a parameter--parity degeneracy in single-mode spectroscopy, lifted by parity resolution or measurements of several multipoles, showing how gravitational spectra probe regular black-hole dynamics beyond the metric.
\end{abstract}
\vspace*{0.1cm}
\maketitle

\section{Introduction}
Regular black holes resolve the central curvature singularity by replacing it with a regular core~\cite{hayward,almasi2025,cadoni2026}.
Traditional realizations rely on nonlinear electrodynamics (NED) or other exotic matter~\cite{ayon-beato-garcia1998}, yet NED-supported regular black holes face severe perturbative instabilities and stringent coupling constraints~\cite{defelice-ned2025,bokulic2026}.
Pure-gravity theories avoid external matter altogether, admitting regular vacuum black holes and their dynamical formation in five and higher dimensions~\cite{bueno-pure2025,aguayo2025,hennigar2025,bueno-formation2025,boyanov2026}, as well as four-dimensional realizations in nonpolynomial gravity~\cite{bueno-four2026,bcr}.
However, the gravitational stability and radiative response of these four-dimensional vacuum solutions remain largely unexplored: the explicit covariant action of Ref.~\cite{bcr} uses curvature-invariant ratios that take an indeterminate $0/0$ form on single-function spherical backgrounds, obstructing direct nonspherical linearization.
Accessing their exterior dynamics therefore requires a covariant formulation that preserves the regular vacuum family while remaining smooth under nonspherical perturbations throughout the exterior.

A key observable of these exterior dynamics is the quasinormal mode (QNM) spectrum: its complex frequencies, fixed by ingoing horizon and outgoing asymptotic boundary conditions~\cite{chandrasekhar-detweiler}, govern ringdown and underpin black-hole spectroscopy~\cite{berti-spectroscopy2006,lvk2026,franchini2026,dyer2026}.
Prior QNM studies of regular black holes have focused on test fields on fixed geometries~\cite{flachi-lemos2013,konoplya-tower2024,konoplya-regular2026}---which are sensitive only to the background metric---or on coupled gravito-electromagnetic perturbations in NED~\cite{meng-zhang2023}.
Because the same regular metric can arise from distinct theories, deriving master equations from pure gravity directly tests a central question: do the curvature interactions sustaining a regular core induce only mild metric-level shifts, or strong dynamical signatures in the spectrum?

Schwarzschild perturbation theory provides a sharp benchmark: odd- and even-parity perturbations obey the distinct Regge--Wheeler and Zerilli equations~\cite{rw,zerilli} yet share identical QNM spectra~\cite{chandrasekhar-detweiler}.
Higher-curvature terms in effective-field-theory extensions of general relativity break this isospectrality~\cite{cano-ringing2022,cano-david2025}, but only perturbatively at small coupling.
By contrast, regular vacuum black holes possess a finite core scale extending into the near-extremal regime.
Comparing both parities across multipoles at finite core scale thus tests isospectrality breaking beyond small-coupling expansions and ties spectral shifts directly to the underlying curvature couplings.

Because spherical reductions do not uniquely determine nonspherical dynamics~\cite{bcr,moreno-classification2023}, we construct a covariant pure-gravity action pairing a curvature-dependent Gauss--Bonnet coupling with the sectional curvature of the nearby stationary two-plane.
Well defined for generic metrics, sectional curvature removes the $0/0$ obstruction; stationarity eliminates orientation tilts at first order---preserving an exact regular vacuum black-hole family---while its second-order tilt response governs the exterior nonspherical dynamics.
For every radiative multipole, direct elimination of the linearized equations and an independent quadratic-action reduction both yield one decoupled second-order master equation per parity, without extra radiative degrees of freedom.
Both sectors share one multipole-dependent tortoise coordinate and recover the Regge--Wheeler and Zerilli equations at zero core scale.

To determine the fundamental spectrum across the nonextremal range, we locate the complex singularities of the radial equations, impose exterior boundary conditions, and cross-validate continued-fraction and matrix methods.
Together, these constructions provide, to our knowledge, the first gravitational perturbation theory and QNM spectrum for regular vacuum black holes in four-dimensional pure gravity.
We introduce the action and background in Sec.~\ref{sec:action}, derive the linearized and master equations in Secs.~\ref{sec:harm}--\ref{sec:masters}, analyze the QNM spectra in Sec.~\ref{sec:qnm}, and conclude in Sec.~\ref{sec:conclusions}, with technical derivations and explicit potentials in Appendices~\ref{app:metric-variation}--\ref{app:rational-potentials}.

\newpage

\section{A regular black hole in pure gravity}
\label{sec:action}

\subsection{A curvature-dependent Gauss--Bonnet coupling}

Borissova and Carballo-Rubio~\cite{bcr} constructed four-dimensional nonpolynomial gravities with regular black-hole vacuum solutions.
Motivated by this framework, we formulate a covariant action reproducing the spherical vacuum dynamics of a regular black-hole family.
The spherical reduction alone does not determine nonspherical perturbations: distinct covariant actions can share this reduction but have different second variations~\cite{bcr,moreno-classification2023}.
Our construction uses the spacetime sectional curvature of the plane tangent to a symmetry sphere, which we extend to a covariant scalar $P$ of the perturbed metric.
For a spacelike two-plane $\Pi$ spanned by $u$ and $v$, the sectional curvature is
\begin{equation}
 k(\Pi)=\frac{R_{\mu\nu\rho\sigma}u^{\mu}v^{\nu}u^{\rho}v^{\sigma}}
 {(u\cdot u)(v\cdot v)-(u\cdot v)^2}.
 \label{eq:sectional}
\end{equation}
Greek indices run over $(t,r,\theta,\phi)$.
On the spherical background, the Riemann components with three angular indices and one normal index vanish.
The angular plane is therefore a stationary point of $k(\Pi)$ under infinitesimal tilts at fixed metric.
In the perturbed spacetime we select the nearby stationary plane $\Pi$ that approaches the angular plane as the perturbation vanishes and define $P=k(\Pi)$ on that plane.

With $P$ defined covariantly, we take the four-dimensional pure gravity action to be
\begin{equation}
 \begin{aligned}
  \mathcal S &= \int \dd^4x\,\sqrt{-g}\,\mathcal L,\\
  \mathcal L &= \frac{R-6\alpha^2P^2}{(1-\alpha^2P)^2}
                +\xi(P)\GB ,
 \end{aligned}
 \label{act}
\end{equation}
where $\alpha$ is the regularization length and $\GB$ is the Gauss--Bonnet density~\cite{lovelock1971},
\begin{equation}
 \GB=R_{\mu\nu\rho\sigma}R^{\mu\nu\rho\sigma}-4R_{\mu\nu}R^{\mu\nu}+R^2.
\end{equation}
To reproduce the spherical vacuum equation of Ref.~\cite{bcr}, we choose the coupling
\begin{equation}
 \xi(P)=\frac{\alpha^2}{4}\left[
 2\ln\frac{1-\alpha^2P}{\alpha^2P}
 -\frac{2}{1-\alpha^2P}-\frac{1}{(1-\alpha^2P)^2}\right].
 \label{eq:couplings}
\end{equation}
The logarithm in Eq.~\eqref{eq:couplings} is real for $0<P<\alpha^{-2}$, where differentiating the coupling gives $\xi'(P)=-\tfrac{\alpha^2}{2P(1-\alpha^2P)^3}$, the coefficient of $\GB\,\delta P$ in the first variation of the Lagrangian.

Varying the action in Eq.~\eqref{act} with respect to $g^{\mu\nu}$ gives the vacuum field equations~\cite{pad}
\begin{equation}
 \EE_{\mu\nu}=Z_{\mu}{}^{\rho\sigma\kappa}R_{\nu\rho\sigma\kappa}-2\nabla^{\rho}\nabla^{\sigma} Z_{\mu\rho\sigma\nu}
           -\tfrac12 g_{\mu\nu}\mathcal L=0 ,
 \label{field}
\end{equation}
where $\mathcal L$\footnote{For the Einstein--Hilbert action, $\mathcal L=R$ and the volume variation gives the term $-\tfrac12 g_{\mu\nu}R$ in the Einstein tensor.} is given in Eq.~\eqref{act} and $Z^{\mu\nu\rho\sigma}\equiv\left.\frac{\partial\mathcal L}{\partial R_{\mu\nu\rho\sigma}}\right|_g$ is the curvature derivative at fixed metric.
The explicit form of $Z^{\mu\nu\rho\sigma}$ and the derivation of the field equations are given in \mbox{Appendix~\ref{app:metric-variation}}.

\subsection{Regular vacuum solution}
\label{sec:vacuum}

Four-dimensional nonpolynomial pure gravity supports a broad class of regular spherical vacuum geometries, with different metric profiles arising from different curvature couplings~\cite{bcr}.
Here we specialize to the couplings in Eqs.~\eqref{act} and~\eqref{eq:couplings}.
For $r>0$, we take the static, spherically symmetric ansatz
\begin{equation}
 ds^2=-N(r)^2F(r)\,\dd t^2
      +\frac{\dd r^2}{F(r)}+r^2\dd\Omega^2,
\end{equation}
where $r$ is the areal radius and $\dd\Omega^2=\dd\theta^2+\sin^2\theta\,\dd\phi^2$ is the line element of the unit two-sphere.
The independent temporal and radial equations obtained from Eq.~\eqref{field} imply $N'=0$, and normalizing time at infinity fixes $N=1$.
The lapse equation admits the first integral~\cite{bcr}
\begin{equation}
 \frac{r^3(1-F)}{r^2-\alpha^2(1-F)}=2M,
\end{equation}
where the integration constant $M>0$ is the ADM mass.
For the chosen couplings, solving this relation gives the Hayward family~\cite{hayward,bcr},
\begin{align}
 ds^2&=-F(r)\,\dd t^2+\frac{\dd r^2}{F(r)}
       +r^2\dd\Omega^2,\label{eq:hayward}\\
 F(r)&=1-\frac{2Mr^2}{r^3+2M\alpha^2}.\label{eq:hayward-F}
\end{align}
At fixed $\alpha$, the mass $M$ labels the members of this family, whose gravitational perturbations we study below.
Each member is an exact vacuum solution of the four-dimensional action: no nonlinear electromagnetic field or exotic matter source is required.
The direct evaluation of all independent four-dimensional field-equation components is given in Appendix~\ref{app:spherical-vacuum}.

The curvature of the symmetry spheres, understood as a spacetime sectional curvature, is
\begin{equation}
 P(r)=\frac{1-F}{r^2}
     =\frac{2M}{r^3+2M\alpha^2}.
 \label{eq:background-P}
\end{equation}
The exact solution in Eqs.~\eqref{eq:hayward} and~\eqref{eq:hayward-F} has the leading asymptotic forms
\begin{equation}
 \begin{aligned}
 F(r)&=1-\frac{2M}{r}+\mathcal O(r^{-4}),
      &&r\to\infty,\\
 F(r)&=1-\frac{r^2}{\alpha^2}+\mathcal O(r^5),
      &&r\to0.
 \end{aligned}
\end{equation}
The far field is Schwarzschild, while the central limit is de Sitter with $\alpha$ as its curvature radius.
These limits characterize the geometry; the vacuum equations are evaluated on the stated domain.
For fixed $\alpha>0$, the background satisfies $0<P<\alpha^{-2}$ at every finite $r>0$, so the coupling $\xi(P)$ is real and smooth.
The limit $\alpha\to0$ at fixed $M$ and $r>0$ recovers Schwarzschild, with the regular core disappearing in this limit.
The horizon structure is controlled by $M_{\mathrm{ext}}\equiv3\sqrt{3}\alpha/4$.
For $M>M_{\mathrm{ext}}$, the metric function has two positive roots, corresponding to an inner horizon and an event horizon, with $r_+^2>3\alpha^2$.
These horizons merge at $M=M_{\mathrm{ext}}$, while $M<M_{\mathrm{ext}}$ gives a horizonless regular geometry.

\newpage
\section{Gravitational perturbations}
\label{sec:harm}

\subsection{Harmonic decomposition}
We begin by separating the angular dependence of the linearized vacuum equations, so that the two parity sectors can be studied through their radial amplitudes.
In the exterior of a nonextremal black hole, we perturb the background metric in Eq.~\eqref{eq:hayward} as
\begin{equation}
 g_{\mu\nu}=\bar g_{\mu\nu}+\varepsilon h_{\mu\nu}
             +\mathcal O(\varepsilon^2),
 \label{eq:metric-expansion}
\end{equation}
where $\bar g_{\mu\nu}$ is the background metric and $\varepsilon$ keeps track of the perturbation order.
Substituting Eq.~\eqref{eq:metric-expansion} into the vacuum field equations and retaining terms linear in $\varepsilon$ gives
\begin{equation}
 \delta\EE_{\mu\nu}=0.
 \label{eq:linearized-field}
\end{equation}
On this spherical background, the perturbations separate into decoupled odd- and even-parity sectors.
We restrict attention to the radiative multipoles $l\ge2$ and adopt the Regge--Wheeler gauge~\cite{rw,zerilli,mp,liu-fang2023,zhao-bardeen2024}.

For each multipole $(l,m)$, we use a real, unit-normalized scalar harmonic $Y_{lm}(\theta,\phi)$ and write $\lambda=l(l+1)$ and $\mu=\lambda-2=(l-1)(l+2)$.
The radial equations are independent of $m$, but we retain both harmonic indices in the decomposition.
The even sector is built from the scalar harmonic, while the odd sector uses the associated axial vector harmonics~\cite{pani},
\begin{equation}
 S_\theta^{lm}=-\frac{\partial_\phi Y_{lm}}{\sin\theta},\qquad
 S_\phi^{lm}=\sin\theta\,\partial_\theta Y_{lm}.
 \label{eq:axial-harmonic-components}
\end{equation}
Using these harmonics, the odd- and even-parity metric perturbations take the following form in the coordinate order $(t,r,\theta,\phi)$:
\begingroup
\small
\setlength{\arraycolsep}{2pt}
\begin{equation}
 h^{\rm odd}_{\mu\nu}=
 \begin{pmatrix}
 0&0&h_0(t,r)S_\theta^{lm}&h_0(t,r)S_\phi^{lm}\\[3pt]
 0&0&h_1(t,r)S_\theta^{lm}&h_1(t,r)S_\phi^{lm}\\[3pt]
 h_0(t,r)S_\theta^{lm}&h_1(t,r)S_\theta^{lm}&0&0\\[3pt]
 h_0(t,r)S_\phi^{lm}&h_1(t,r)S_\phi^{lm}&0&0
 \end{pmatrix},
 \label{eq:metric-odd}
\end{equation}
\setlength{\arraycolsep}{1pt}
\begin{equation}
 h^{\rm even}_{\mu\nu}=
 \begin{pmatrix}
 FH_0(t,r)&H_1(t,r)&0&0\\[3pt]
 H_1(t,r)&\dfrac{H_2(t,r)}{F}&0&0\\[3pt]
 0&0&r^2K(t,r)&0\\[3pt]
 0&0&0&r^2K(t,r)\sin^2\theta
 \end{pmatrix}Y_{lm}(\theta,\phi).
 \label{eq:metric-even}
\end{equation}
\endgroup
The odd amplitudes $h_0,h_1$ and the even amplitudes $H_0,H_1,H_2,K$ depend on $t,r$; dots and primes denote derivatives with respect to these coordinates.
The $(\theta,\phi)$ arguments of $S_\theta^{lm},S_\phi^{lm}$ and the multipole indices on the amplitudes are suppressed in the matrices.

The static background also allows the time dependence to be separated.
For a mode of frequency $\omega$, we factor out $e^{-i\omega t}$ and retain the same symbols for the radial amplitudes.
Substituting Eqs.~\eqref{eq:metric-odd} and~\eqref{eq:metric-even} into the linearized field equations then leaves ten component equations whose angular dependence is carried by $Y_{lm}$ and its derivatives.
We reduce these derivatives using the spherical-harmonic equation,
\begin{equation}
 \left(\partial_\theta^2+\cot\theta\,\partial_\theta
       +\frac{\partial_\phi^2}{\sin^2\theta}\right)Y_{lm}
 =-\lambda Y_{lm},
 \label{eq:harmonic-conventions}
\end{equation}
and its angular derivatives.
The remaining second derivatives in the angular components can be written in the standard combinations~\cite{mp}
\begin{equation}
\begin{aligned}
 W_{lm}&=\left(\partial_\theta^2-\cot\theta\,\partial_\theta
       -\frac{\partial_\phi^2}{\sin^2\theta}\right)Y_{lm},\\
 X_{lm}&=2\left(\partial_\theta\partial_\phi
                    -\cot\theta\,\partial_\phi\right)Y_{lm}.
 \label{eq:coordinate-angular-functions}
\end{aligned}
\end{equation}
The functions $W_{lm},X_{lm}$ describe the trace-free angular part; their $(\theta,\phi)$ arguments are again suppressed.
Using this angular basis, we decompose the field equations in terms of the normalized linearized field tensor,
\begin{equation}
 E^{(1)}_{\mu\nu}
 =\left[1-\frac{\alpha^2(1-F)}{r^2}\right]^2
 e^{i\omega t}\delta\EE_{\mu\nu}.
 \label{eq:normalized-field-tensor}
\end{equation}
Then, we denote the even- and odd-parity radial coefficients in its harmonic decomposition by $e$ and $o$, respectively.
The coefficients are linear in the radial amplitudes and their derivatives, and the vacuum equations require each to vanish.
The subscripts $tt,tr,rr$ identify the temporal and radial components, $t,r$ the mixed angular components, and $K,G$ the angular trace and trace-free parts.
The scalar and mixed angular components decompose as
\begin{align}
 E^{(1)}_{ab}&=e_{ab}(r)Y_{lm},
 \label{eq:coordinate-scalar-fields}\\
 E^{(1)}_{a\theta}&=e_a(r)\partial_\theta Y_{lm}+o_a(r)S_\theta^{lm},
 \label{eq:coordinate-theta-fields}\\
 E^{(1)}_{a\phi}&=e_a(r)\partial_\phi Y_{lm}+o_a(r)S_\phi^{lm},
 \label{eq:coordinate-phi-fields}
\end{align}
where $a,b\in\{t,r\}$.
The angular trace, difference, and off-diagonal component give
\begin{align}
 E^{(1)}_{\theta\theta}+\csc^2\theta\,E^{(1)}_{\phi\phi}
 &=2r^2e_K(r)Y_{lm},
 \label{eq:coordinate-angular-trace}\\
 E^{(1)}_{\theta\theta}-\csc^2\theta\,E^{(1)}_{\phi\phi}
 &=e_G(r)W_{lm}-o_G(r)\csc\theta\,X_{lm},
 \label{eq:coordinate-angular-difference}\\
 2E^{(1)}_{\theta\phi}
 &=e_G(r)X_{lm}+o_G(r)\sin\theta\,W_{lm}.
 \label{eq:coordinate-angular-offdiagonal}
\end{align}
The mixed and trace-free angular components contain both parity sectors, but their different harmonics allow the two sectors to be isolated by orthogonality.
Multiplying by the corresponding harmonics and integrating with $\dd\Omega=\sin\theta\,\dd\theta\,\dd\phi$ therefore removes the angular dependence.
For the scalar components, this projection uses the normalization
\begin{equation}
 \int Y_{lm}Y_{l'm'}\,\dd\Omega=\delta_{ll'}\delta_{mm'}.
 \label{eq:projection-norms}
\end{equation}
For example, the $tt$ equation gives the radial equation
\begin{equation}
 e_{tt}(r)=\left[1-\frac{\alpha^2(1-F)}{r^2}\right]^2 e^{i\omega t}
 \int Y_{lm}\delta\EE_{tt}\,\dd\Omega=0.
 \label{eq:harmonic-projection}
\end{equation}
Applying the same procedure to the mixed and angular combinations displayed above isolates the remaining radial equations.
Equivalently, after using Eq.~\eqref{eq:harmonic-conventions}, one may set the coefficients of the independent angular functions to zero.
This gives three odd equations for $o_t,o_r,o_G$ and seven even equations for $e_{tt},e_{tr},e_{rr},e_t,e_r,e_K,e_G$, whose explicit forms are presented below.

\subsection{Odd-parity perturbations}
We apply the harmonic projection to the odd sector to obtain the radial equations for $h_0$ and $h_1$.
The mixed angular components give two equations, while the trace-free angular components give a third.
To remove common background denominators from this system, we introduce the rescaled projections
\begin{equation}
 \bar o_t=-2r^2o_t,\qquad
 \bar o_r=2Fr^2o_r,\qquad
 \bar o_G=rFo_G.
 \label{eq:barred-odd-projections}
\end{equation}
In terms of the Regge--Wheeler amplitudes, these projections are
\begin{align}
 &\begin{aligned}
 \bar o_t&=i\omega r^2Fh_1'
+2i\omega rF\bigl[1+3\eta(\mu-b)\bigr]h_1+r^2Fh_0''\\
 &\quad -6\eta rFb\,h_0'-\Bigl\{\mu \gamma
       +2F\bigl[1+6\eta(\mu-b)\bigr]\Bigr\}h_0,
 \end{aligned}\label{eq:axial-t}\displaybreak[2]\\[3pt]
 &\begin{aligned}
 \bar o_r&=i\omega r^2h_0'-2i\omega r\bigl[1+3\eta\mu \bigr]h_0
       +\bigl[F\mu \gamma-\omega^2r^2\bigr]h_1,
 \end{aligned}\label{eq:axial-r}\displaybreak[2]\\[3pt]
 &\begin{aligned}
 \bar o_G&=rF(F\gamma h_1)'-6\eta bF^2\gamma h_1
       -6i\eta r^2F\omega(h_0'+i\omega h_1)\\
 &\quad+i\omega r\bigl[\gamma+18\eta F(1+2\eta b)\bigr]h_0.
 \end{aligned}\label{eq:axial-tensor}
\end{align}
The vacuum equations are obtained by setting all three barred projections to zero.
The coefficients are expressed through $b=1-F$ and the dimensionless background functions
\begin{align}
 b=\frac{2Mr^2}{r^3+2M\alpha^2},\quad
 \eta=\frac{\alpha^2}{r^2},\quad
 \gamma=1+6\eta(\mu+b).
 \label{eq:component-odd-coefficients}
\end{align}
The first two equations form a closed system for $h_0,h_1$; the third follows from them through the odd-parity Bianchi identity given below.
We reduce this system to a single master equation in Sec.~\ref{sec:odd}.

\subsection{Even-parity perturbations}
The even-parity sector contains the four radial amplitudes $H_0,H_1,H_2,K$.
Applying the harmonic projection to this sector gives seven coupled radial equations, including the constraints needed to reduce the system.
As in the odd sector, we remove common background factors by defining
\begin{equation}
 \begin{alignedat}{3}
 \bar e_{tt}&=\frac{2r^2}{F}e_{tt},\quad &\bar e_{tr}&=2Fr^2e_{tr},\quad &\bar e_{rr}&=2F^2r^2e_{rr},\\
 \bar e_t&=2re_t, &\bar e_r&=4Fre_r,\\
 \bar e_K&=4Fr^2e_K, &\bar e_G&=2Fe_G.
 \end{alignedat}
 \label{eq:barred-even-projections}
\end{equation}
The rescaled projections take the form
\begin{align}
 &\begin{aligned}
 \bar e_{tt}&=2rFH_2'+\bigl[\lambda+2-6\eta b(1+F)\bigr]H_2\\
 &\quad-2r^2FK''-r(\beta+4F)K'+\mu(\sigma+6\eta)K,
 \end{aligned}\label{eq:polar-tt}\displaybreak[2]\\[3pt]
 &\begin{aligned}
 \bar e_{tr}&=F\lambda H_1-2i\omega rFH_2+2i\omega r^2FK'\\
 &\quad-i\omega r(1-3F-3\eta b^2)K,
 \end{aligned}\label{eq:polar-tr}\displaybreak[2]\\[3pt]
 &\begin{aligned}
 \bar e_{rr}&=F\lambda H_0-2rF^2H_0'-2F\bigl[1-3\eta b(1+F)\bigr]H_2\\
 &\quad-4i\omega rFH_1+rF\beta K'+\bigl[2\omega^2r^2-F\mu(\sigma+6\eta)\bigr]K,
 \end{aligned}\label{eq:polar-rr}\displaybreak[2]\\[3pt]
 &\begin{aligned}
 \bar e_t&=rFH_1'+b\bigl[1-3\eta(1+F)\bigr]H_1
       +i\omega r(H_2+\sigma K),
 \end{aligned}\label{eq:polar-t}\displaybreak[2]\\[3pt]
 &\begin{aligned}
 \bar e_r&=2rFH_0'+(1-3F-3\eta b^2-6\eta F\mu)H_0\\
 &\quad+2i\omega rH_1+(\beta+6\eta F\mu)H_2-2rF\sigma K'+6\eta F\mu K,
 \end{aligned}\label{eq:polar-r}\displaybreak[2]\\[3pt]
 &\begin{aligned}
 \bar e_K&=F\bigl\{\lambda\sigma H_0+r\bigl[F-3+3\eta b(3+F)\bigr]H_0'-2r^2FH_0''\bigr\}\\
 &-2i\omega r(2rFH_1'+\beta H_1)-rF\beta H_2'+(2\omega^2r^2+F\rho)H_2\\
 &+2rF\bigl\{rF(1-6\eta b)K''+\bigl[1+F-9\eta b^2(1-2\eta)\bigr]K'\bigr\}\\
 &+\bigl[2\omega^2r^2(1-6\eta b)+F\kappa\bigr]K,
 \end{aligned}\label{eq:polar-trace}\displaybreak[2]\\[3pt]
 &\begin{aligned}
 \bar e_G&=-6\eta rF^2H_0'+F\nu H_0+6\eta rF^2H_2'-F\nu H_2\\
 &\quad-6\eta r^2F^2K''+6\eta rF\bigl[2F-1+3\eta b(1+F)\bigr]K'\\
 &\quad+3\eta\bigl[F\mu(1+6\eta b)-2\omega^2r^2\bigr]K.
 \end{aligned}\label{eq:polar-tensor}
\end{align}
The vacuum equations require all seven barred projections to vanish.
Their background dependence is encoded in the coefficients
\begin{equation}
 \begin{aligned}
 \sigma&=1+3\eta(\mu-2b),\\
 \beta&=1+F-3\eta b(1+3F),\\
 \rho&=-\lambda\sigma-12\eta b(2F+3\eta b),\\
 \kappa&=3\eta\mu\bigl[\lambda-4b+6\eta b(\lambda-b)\bigr],\\
 \nu&=\sigma+12\eta F+18\eta^2b(1+F).
 \end{aligned}
 \label{eq:polar-angular-coeff}
\end{equation}
The $tt$ equation, Eq.~\eqref{eq:polar-tt}, contains no $\omega$ dependence and constrains $H_2,K$ and their radial derivatives.
The $tr$ equation, Eq.~\eqref{eq:polar-tr}, is algebraic in $H_1$ and determines it in terms of $H_2,K$ and $K'$.
In Sec.~\ref{sec:polar}, these two constraints are used to eliminate $H_1$ and express $K$ in terms of the remaining polar variable.
The trace-free angular equation, Eq.~\eqref{eq:polar-tensor}, recovers $H_0=H_2$ in the Schwarzschild limit~\cite{mp}, providing a consistency check.
At finite $\alpha$, its derivative terms must be retained, and this equality is not assumed.

The dependencies among the component equations follow from the linearized Bianchi identities.
We denote the radial divergence operator by $\mathcal D_{\rm div}$, where the subscript stands for divergence:
\begin{equation}
 \mathcal D_{\rm div}w=w'+\frac{2-6\eta b}{r}w. 
\end{equation}
Diffeomorphism invariance gives the generalized Bianchi identity $\nabla^\mu\EE_{\mu\nu}\equiv0$~\cite{pad}.
On the vacuum background $\bar\EE_{\mu\nu}=0$, it reduces at linear order to $\bar\nabla^\mu\delta\EE_{\mu\nu}=0$, where $\bar\nabla$ is the Levi--Civita covariant derivative of the background metric $\bar g_{\mu\nu}$.
Its harmonic projections give one odd-parity relation and three even-parity relations for arbitrary radial amplitudes:
\begin{align}
 &\begin{aligned}
 0&\equiv\frac{i\omega}{F}o_t+\mathcal D_{\rm div}(Fo_r)
       -\frac{\mu}{2r^2}o_G,
 \end{aligned}\label{eq:bianchi-axial}\displaybreak[2]\\[3pt]
 &\begin{aligned}
 0&\equiv\frac{i\omega}{F}e_{tt}+\mathcal D_{\rm div}(Fe_{tr})
       -\frac{\lambda}{r^2}e_t,
 \end{aligned}\label{eq:bianchi-time}\displaybreak[2]\\[3pt]
 &\begin{aligned}
 0&\equiv\frac{i\omega}{F}e_{tr}\!+\!\mathcal D_{\rm div}(Fe_{rr})
       \!+\! \frac{F'}{2F^2}e_{tt}\!+\!\frac{F'}2e_{rr}\!-\!\frac\lambda{r^2}e_r\!-\!\frac2r e_K,
 \end{aligned}\label{eq:bianchi-radial}\displaybreak[2]\\[3pt]
 &\begin{aligned}
 0&\equiv\frac{i\omega}{F}e_t+\mathcal D_{\rm div}(Fe_r)
       +e_K-\frac{\mu}{2r^2}e_G.
 \end{aligned}\label{eq:bianchi-polar}
\end{align}
By Eq.~\eqref{eq:bianchi-axial}, the odd-parity radial equation~\eqref{eq:axial-tensor} follows from Eqs.~\eqref{eq:axial-t} and~\eqref{eq:axial-r}, leaving two independent odd-parity radial equations.
In the even sector, Eqs.~\eqref{eq:bianchi-time}--\eqref{eq:bianchi-polar} imply that Eqs.~\eqref{eq:polar-t}, \eqref{eq:polar-r}, and~\eqref{eq:polar-tensor} follow successively from Eqs.~\eqref{eq:polar-tt}--\eqref{eq:polar-rr} and~\eqref{eq:polar-trace}.
Thus the seven even-parity equations reduce to a system of four independent equations.
In the next section, we use these constraints to eliminate the other metric amplitudes and obtain one master equation for each parity.

\section{Master equations}
\label{sec:masters}
For radiative multipoles $l\ge2$, we reduce the radial equations of the previous section to a single second-order master equation in each parity sector.
We introduce a master variable and use the constraints to express the metric amplitudes in terms of this variable and its derivatives.
The reduction retains the time dependence $e^{-i\omega t}$, with primes denoting derivatives with respect to $r$.
Using the definitions of $b$, $\eta$, and $\gamma$ in Eq.~\eqref{eq:component-odd-coefficients}, we introduce the background coefficient common to both sectors,
\begin{equation}
 k_1={}(1+6\eta b)(1+6\eta F)
      +6\eta\mu (1-6\eta F).
 \label{eq:master-k1}
\end{equation}
As we show below, both parity sectors admit the same effective tortoise coordinate, which we define by
\begin{equation}
 \frac{\dd r_*}{\dd r}=\frac1F\sqrt{\frac{k_1}{\gamma}},
 \qquad
 \frac{\dd}{\dd r_*}=F\sqrt{\frac{\gamma}{k_1}}\,\frac{\dd}{\dd r}.
 \label{eq:wave-coordinate}
\end{equation}
At nonzero $\alpha$, this coordinate depends on $l$ through $k_1/\gamma$ and is real and monotonically increasing throughout the black-hole exterior.
In the Schwarzschild limit $\alpha=0$, $k_1=\gamma=1$, so Eq.~\eqref{eq:wave-coordinate} reduces to $\dd r_*/\dd r=1/F$, recovering the standard tortoise coordinate~\cite{chandrasekhar-detweiler}.

\subsection{Odd-parity perturbations}
\label{sec:odd}
The coupled odd-parity amplitudes $h_0$ and $h_1$ describe one propagating degree of freedom.
We reduce their equations to a single second-order equation by introducing the master variable
\begin{equation}
 u_-=\left(1\!+\! \frac{2M\alpha^2}{r^3}\right)^2
 \left[\left(\frac1r\!+\!\frac{3(\lambda\!-\!2)\alpha^2}{r^3}\right)h_0
 \!-\! \frac12h_0'\!-\! \frac{i\omega}{2}h_1\right].
 \label{eq:odd-variable}
\end{equation}
We construct this master variable from the quadratic action of the present theory using the auxiliary-field method~\cite{defelice-suyama-tanaka,kms}; the details are given in Appendix~\ref{app:wave-coeff}.
In the Schwarzschild limit $\alpha=0$, $u_-=W/(2r)$, where $W$ is the odd-parity master variable of Thompson et al.~\cite{thompson-chen-whiting}.

The definition eliminates $h_0'$ from Eq.~\eqref{eq:axial-r}, while its radial derivative eliminates $h_0''$ from Eq.~\eqref{eq:axial-t}.
The remaining derivative of $h_1$ cancels in Eq.~\eqref{eq:axial-t}, so the metric amplitudes can be reconstructed from $u_-$ as:
\begin{equation}
 h_0=-P_-(u_-'+\zeta u_-),\qquad h_1=i\omega T_-u_-,
 \label{eq:odd-elimination-body}
\end{equation}
where $\zeta=2[1+3\eta(\lambda-2)]/r$ and the coefficients in these reconstruction relations are
\begin{equation}
 T_-=\frac{2r^2(1-\eta b)^2}{F(\lambda-2)\gamma},\qquad
 P_-=\frac{2Fr^2(1-\eta b)^2}{(\lambda-2)k_1}.
 \label{eq:odd-weights-body}
\end{equation}
Substituting these expressions for $h_0$ and $h_1$ into Eq.~\eqref{eq:odd-variable} yields a closed second-order radial equation for $u_-$,
\begin{equation}
 \begin{aligned}
 \big[P_-(u_-'+\zeta u_-)\big]' &-\zeta P_- (u_-'+\zeta u_-)\\
 &+\big[\omega^2T_--2(1-\eta b)^2\big]u_-=0.
 \end{aligned}
 \label{eq:odd-evolution-body}
\end{equation}
Once this equation is satisfied, the Bianchi identity~\eqref{eq:bianchi-axial} ensures that the corresponding metric amplitudes satisfy the remaining odd-parity equation as well, without imposing any additional constraint.

We next express this radial equation in the effective tortoise coordinate defined in Eq.~\eqref{eq:wave-coordinate}. To remove the resulting first-derivative term, we introduce the normalized master variable
\begin{equation}
 \Psi_-=W_-u_-,
 \label{eq:odd-wave-variable}
\end{equation}
where
\begin{equation}
 W_-=(T_-P_-)^{1/4}
 =\sqrt{\frac{2}{\lambda-2}}\,
   \frac{r(1-\eta b)}{(k_1\gamma)^{1/4}}.
 \label{eq:odd-normalization-body}
\end{equation}
Finally, the radial equation takes the standard wave form
\begin{equation}
 \frac{\dd^2\Psi_-}{\dd r_*^2}
       +\big[\omega^2-V_-(r)\big]\Psi_-=0,
 \label{eq:odd-master}
\end{equation}
with the effective potential
\begin{equation}
 V_-=\frac{U_-}{T_-}+\frac1{W_-}\frac{\dd^2W_-}{\dd r_*^2}.
 \label{eq:odd-liouville-body}
\end{equation}
The coefficient $U_-$ in Eq.~\eqref{eq:odd-liouville-body} is given by $U_-=2(1-\eta b)^2+\zeta^2P_--(\zeta P_-)'$.
Substituting this expression gives the equivalent compact form
\begin{equation}
 V_- =\frac{F(\lambda-2)\gamma}{r^2}
       +\frac1{W_-}
       \left[\frac1{r_*'}\left(\frac{\dd}{\dd r}-\zeta\right)\right]^2W_-.
 \label{eq:odd-potential}
\end{equation}
Here $r_*'=\dd r_*/\dd r$; the differential operator acts twice on $W_-$, including the radial dependence of its own coefficients.
The Mathematica notebooks for the analytic derivation are publicly available~\cite{regular-bh-qnm-code}.
The explicit expression for $V_-$ is given in Appendix~\ref{app:rational-potentials}.
In the Schwarzschild limit, $k_1=\gamma=1$, $\zeta=2/r$, and $W_-\propto r$, yielding the Regge--Wheeler potential~\cite{rw},
\begin{equation}
 V_-\big|_{\alpha=0}
 =\left(1-\frac{2M}{r}\right)
  \left(\frac{\lambda}{r^2}-\frac{6M}{r^3}\right).
 \label{eq:odd-rw}
\end{equation}

\subsection{Even-parity perturbations}
\label{sec:polar}
In the even-parity sector, we use the constraint equations to reduce the coupled metric perturbations to a single second-order master equation.
For this purpose, we introduce the master variable
\begin{equation}
 u_+=2rF(H_2\!-\! rK')+\left[r(\lambda-\!2)+\frac{6M}{(1+2M\alpha^2/r^3)^2}\right]K.
 \label{eq:even-variable}
\end{equation}
We construct this master variable from the quadratic action of the present theory; the details are given in Appendix~\ref{app:wave-coeff}.
In the Schwarzschild limit $\alpha=0$, $u_+=2(\lambda-2+6M/r)Z$, where $Z$ is the even-parity master variable of Thompson et al.~\cite{thompson-chen-whiting}.

We first express the metric amplitudes in terms of $u_+$ using the constraint equations.
Replacing $H_2$ and $H_2'$ in the $tt$ equation, Eq.~\eqref{eq:polar-tt}, with the definition above and its radial derivative cancels both $K''$ and $K'$, giving
\begin{align}
 \lambda E K&=2Fu_+'+\frac{\lambda-12\eta Fb}{r}\,u_+,
 \label{eq:even-K}\\
 E&=\mu (1-6\eta F)+3b(1-\eta b).
 \label{eq:even-E-body}
\end{align}
For the nonextremal black holes considered here, $E>0$ outside the horizon, so this elimination is nonsingular throughout the exterior.
The $tr$ equation, Eq.~\eqref{eq:polar-tr}, then determines $H_1$,
\begin{equation}
 \lambda F H_1=i\omega(u_+-\lambda rK).
 \label{eq:even-shift-body}
\end{equation}
The amplitude $H_2$ follows directly from the definition of the master variable:
\begin{equation}
 H_2=rK'+\frac{u_+-r[\mu+3b(1-\eta b)]K}{2rF}.
 \label{eq:even-H2-reconstruction}
\end{equation}
Thus $K$ and $H_1$ depend on $u_+$ and $u_+'$, while $H_2$ also involves $u_+''$ through $K'$.

The remaining amplitude $H_0$ can be obtained without integration.
Adding Eq.~\eqref{eq:polar-rr}, divided by $F$, to Eq.~\eqref{eq:polar-r} cancels the $H_0'$ terms and yields
\begin{equation}
 \begin{aligned}
 EH_0={}&\bigl[b-3\eta b^2-6\eta F\mu\bigr]H_2+r(2F\sigma-\beta)K'\\
 &+2i\omega rH_1+\left\{\mu\bigl[1+3\eta\mu\bigr]
 -\frac{2\omega^2r^2}{F}\right\}K.
 \end{aligned}
 \label{eq:even-lapse-elimination}
\end{equation}
Substituting the expressions for $K$, $H_1$, and $H_2$ cancels the terms proportional to $u_+''$, so $H_0$ depends only on $u_+$ and $u_+'$.
Differentiating this result and using Eq.~\eqref{eq:polar-rr} to eliminate $H_0'$ gives a closed second-order equation for the master variable,
\begin{equation}
 (P_+u_+')'+(\omega^2T_+-U_+)u_+=0,
 \label{eq:even-evolution-body}
\end{equation}
where
\begin{equation}
 \begin{aligned}
 T_+&=\frac{\mu k_1}{2\lambda F(1-\eta b)^2E^2},&
 P_+&=\frac{\mu F\gamma}{2\lambda(1-\eta b)^2E^2}.
 \end{aligned}
 \label{eq:even-weights-body}
\end{equation}
The coefficient $U_+$ is given by
\begin{equation}
 \begin{aligned}
 U_+={}&T_+\bigg[
 \frac{\lambda F[1+6\eta(3F-2)+18\eta^2b(1+F)]}{2r^2k_1}
 -\frac{\lambda^2}{4r^2}\bigg]\\
 &+P_+\left(\frac{\lambda}{2rF}-\frac{6\eta b}{r}\right)^2
 -\left[P_+\left(\frac{\lambda}{2rF}-\frac{6\eta b}{r}\right)\right]'.
 \end{aligned}
 \label{eq:even-energy-weight-body}
\end{equation}
The derivative in the last line acts on the entire bracket.

As a consistency check, substituting the metric amplitudes obtained above into the $rr$ equation gives
\begin{equation}
 \bar e_{rr}=-8rF^2(1-\eta b)^2\mathcal M_+[u_+].
 \label{eq:even-reconstruction-residual}
\end{equation}
Here $\mathcal M_+[u_+]$ denotes the left-hand side of Eq.~\eqref{eq:even-evolution-body}, and the prefactor is nonzero throughout the exterior.
The trace-free angular equation reduces to the same master equation, while the Bianchi identities ensure that the remaining components also vanish once this equation is satisfied.

Since $T_+/P_+=k_1/(F^2\gamma)$, we use the same effective tortoise coordinate as in the odd-parity sector, Eq.~\eqref{eq:wave-coordinate}.
To remove the resulting first-derivative term, we introduce the normalized master variable
\begin{equation}
 \Psi_+=W_+u_+,
 \label{eq:even-wave-variable}
\end{equation}
where
\begin{equation}
 W_+=(T_+P_+)^{1/4}
 =\sqrt{\frac{\mu}{2\lambda}}\,
   \frac{(k_1\gamma)^{1/4}}{(1-\eta b)E}.
 \label{eq:even-normalization-body}
\end{equation}
Finally, the radial equation takes the standard wave form
\begin{equation}
 \frac{\dd^2\Psi_+}{\dd r_*^2}
       +\big[\omega^2-V_+(r)\big]\Psi_+=0,
 \label{eq:even-master}
\end{equation}
with the effective potential
\begin{equation}
 V_+=\frac{U_+}{T_+}+\frac1{W_+}\frac{\dd^2W_+}{\dd r_*^2}.
 \label{eq:even-liouville-body}
\end{equation}
Substituting the expression for $U_+$ gives the equivalent compact form
\begin{equation}
 \begin{aligned}
 V_+(r)={}&\frac{\lambda F}{2r^2k_1}
       \big[1+6\eta(3F-2)+18\eta^2b(1+F)\big]
       -\frac{\lambda^2}{4r^2}\\
 &+\frac1{W_+}\!
 \left[\frac1{r_*'}\left(\frac{\dd}{\dd r}
              -\frac{\lambda}{2rF}+\frac{6\eta b}{r}\right)\right]^2W_+.
 \end{aligned}
 \label{eq:even-potential}
\end{equation}
As in odd parity, the squared operator acts on both the normalization and its own radial coefficients.
This expression is exact at finite $\alpha$.
The explicit expression for $V_+$ is given in Appendix~\ref{app:rational-potentials}.
At $\alpha=0$, $k_1=\gamma=1$, $E=\mu+6M/r$, and $W_+\propto E^{-1}$; the potential becomes the Zerilli potential~\cite{zerilli,mp},
\begin{equation}
 V_+\big|_{\alpha=0}=\left(1-\frac{2M}{r}\right)
 \frac{\mu^2r^2(\lambda r+6M)+36M^2[\mu r+2M]}
 {r^3[\mu r+6M]^2}.
 \label{eq:even-zerilli}
\end{equation}
The constraint reduction thus leaves two radiative degrees of freedom, described by Eqs.~\eqref{eq:odd-master} and~\eqref{eq:even-master}.
Both parity sectors share the same effective tortoise coordinate but have different effective potentials.

\section{Quasinormal mode frequencies}
\label{sec:qnm}
With the odd- and even-parity master equations established, we now study the QNMs that describe the damped gravitational response of the regular vacuum black hole~\cite{chandrasekhar-detweiler,pani}.
Previous studies of this regular geometry have considered scalar test fields~\cite{flachi-lemos2013,konoplya-regular2026} and coupled gravito-electromagnetic perturbations in Einstein gravity with nonlinear electrodynamics~\cite{meng-zhang2023}.
Recent analyses constrain the electromagnetic couplings and perturbative behavior of regular solutions~\cite{bokulic2026,defelice-ned2025}.
Here the same regular metric is an exact vacuum solution of pure gravity, and its radiative perturbations are governed by the two decoupled gravitational sectors derived in Sec.~\ref{sec:masters}.
The same background geometry can therefore support different gravitational spectra, allowing QNMs to probe the dynamics underlying the metric.
This sensitivity to interactions also appears in scalar--tensor effective theories~\cite{mukohyama2025} and higher-derivative corrections to charged-black-hole spectra~\cite{boyce2025}.
Parity degeneracy is broken in noncommutative gravity~\cite{herceg2025} but preserved in the gravitational sector of a bumblebee model~\cite{bumblebee}.
We formulate the exterior boundary-value problem and compute the fundamental frequencies of both parities using independent continued-fraction and matrix methods, examining the frequency shifts and the breaking of Schwarzschild isospectrality induced by the core scale.

\subsection{Singularities and boundary conditions}
\label{sec:qnm-boundary}
To study the singularities and boundary behavior of the radial equations for each multipole $l\ge2$, we introduce the radial function associated with the effective tortoise coordinate in Eq.~\eqref{eq:wave-coordinate},
\begin{equation}
 \bar{F}_l(r)\equiv\frac{\dd r}{\dd r_*}
 =F(r)\sqrt{\frac{\gamma(r)}{k_1(r)}}.
 \label{eq:qnm-effective-radial-definition}
\end{equation}
The matrix method uses the normalized amplitudes $\Psi_\pm$, whose equations in the areal radius are
\begin{equation}
 \bar{F}_l^2\Psi_\pm''+\bar{F}_l\bar{F}_l'\Psi_\pm'
 +(\omega^2-V_\pm)\Psi_\pm=0.
 \label{eq:qnm-normalized-radial-equation}
\end{equation}
The continued-fraction method uses $u_\pm$, whose equations have rational coefficients suited to singularity analysis and series expansion.
With $\Psi_\pm=W_\pm u_\pm$ as defined in Sec.~\ref{sec:masters} and $T_\pm/P_\pm=1/\bar{F}_l^2$, their radial equations read
\begin{equation}
 u_\pm''+\frac{P_\pm'}{P_\pm}u_\pm'
 +\left(\frac{\omega^2}{\bar{F}_l^2}
             -\frac{U_\pm}{P_\pm}\right)u_\pm=0.
 \label{eq:qnm-rational-radial-equation}
\end{equation}
The two formulations determine the same quasinormal frequencies when their boundary conditions are transformed consistently under this normalization.

To choose the expansion coordinate for the continued-fraction method, we first identify the finite singularities of the radial equation in the complex $r$ plane.
Complex singularities also organize local series solutions in the geometric analysis of Heun equations~\cite{rodriguez2026}.
The background factors can be written in terms of the polynomials
\begin{equation}
 \begin{aligned}
 G_l(r)&\equiv r^2(r^3+2M\alpha^2)\gamma,\\
 K_l(r)&\equiv r^4(r^3+2M\alpha^2)^2k_1.
 \end{aligned}
 \label{eq:qnm-singularity-polynomials}
\end{equation}
The squared effective radial function then takes the factorized form
\begin{equation}
 \bar{F}_l^2(r)=
 \frac{r^2(r^3-2Mr^2+2M\alpha^2)^2G_l(r)}
 {(r^3+2M\alpha^2)K_l(r)}.
 \label{eq:qnm-effective-radial-function}
\end{equation}
For a nonextremal black hole with $\alpha>0$, the two positive roots of the cubic numerator factor locate the outer and inner horizons, while the remaining numerator and denominator roots determine the additional zeros and poles.
Simple zeros and poles become square-root branch points of $\bar{F}_l$; the horizon-series analysis uses the rational coefficients of Eq.~\eqref{eq:qnm-rational-radial-equation}.

The finite coefficient singularities are identified from the complete equation~\eqref{eq:qnm-rational-radial-equation} after cancelling common factors in all its coefficients.
For generic nonzero core scale, the odd- and even-parity equations contain 22 and 20 distinct finite singularities, respectively.
The parity difference arises from the zeros of $K_l$ in the odd sector and of $E$ in the even sector: $K_l$ has degree ten, whereas the numerator of the reduced rational function $E$ has degree eight.
The continued-fraction calculation accounts for these singularities by checking the mapped locations of the complete root set and retaining the full radial coefficients in the recurrence, as described in Sec.~\ref{sec:qnm-methods}.

On the real exterior, both background factors in Eq.~\eqref{eq:qnm-effective-radial-definition} are positive, making the effective tortoise coordinate real and monotonically increasing.
Since these factors coincide at the outer horizon, the radial function and tortoise coordinate have the near-horizon expansions
\begin{equation}
 \begin{aligned}
 &\bar{F}_l(r)=F'(r_+)(r-r_+)+O((r-r_+)^2),\\
 &r_*=\frac{1}{F'(r_+)}\ln\frac{r-r_+}{r_+}+O(1).
 \end{aligned}
 \label{eq:qnm-horizon-expansion}
\end{equation}
Here $F'(r_+)=(r_+^2-3\alpha^2)/r_+^3>0$ for a nonextremal outer horizon, and the effective potentials behave as $V_\pm=O(F)$.
At spatial infinity, the corresponding expansions are
\begin{equation}
 \begin{aligned}
 &\bar{F}_l(r)=1-\frac{2M}{r}+O(r^{-2}),\\
 &r_*=r+2M\ln\frac{r}{r_+}+O(1),
 \end{aligned}
 \label{eq:qnm-tortoise-asymptotics}
\end{equation}
while $V_\pm=\lambda/r^2+O(r^{-3})$.
The potentials thus vanish at both endpoints, where the leading solutions are plane waves in $r_*$.
With our time convention, the QNM boundary conditions select an ingoing wave at the future horizon and an outgoing wave at infinity~\cite{chandrasekhar-detweiler}:
\begin{equation}
 \Psi_\pm\sim
 \begin{cases}
 e^{-i\omega r_*}, &r_*\to-\infty,\\
 e^{+i\omega r_*}, &r_*\to+\infty.
 \end{cases}
 \label{eq:qnm-bc}
\end{equation}

For the continued-fraction calculation, these boundary conditions are translated to the unnormalized amplitudes $u_\pm$ using the wave normalizations.
Both normalization factors remain finite and nonzero at the outer horizon; at infinity, the odd-parity factor grows linearly with radius, while the even-parity factor tends to a nonzero constant.
Together with the coordinate asymptotics above, this gives
\begin{equation}
 u_\pm\sim
 \begin{cases}
 \bigl[(r-r_+)/r_+\bigr]^{-i\omega/F'(r_+)},
       &r\to r_+,\\[2pt]
 e^{i\omega r}(r/r_+)^{2iM\omega-d_\pm},
       &r\to\infty,
 \end{cases}
 \label{eq:qnm-amplitude-asymptotics}
\end{equation}
where $d_-=1$ and $d_+=0$.
The next subsection implements the boundary conditions for $u_\pm$ in the continued-fraction expansion and those for $\Psi_\pm$ in the matrix method.

\subsection{Numerical methods}
\label{sec:qnm-methods}
We briefly introduce the continued-fraction and matrix methods, which provide independent calculations of the quasinormal frequencies for cross-validation.
The continued-fraction method constructs a horizon series of the rational amplitude equation~\eqref{eq:qnm-rational-radial-equation} whose continuation satisfies the outgoing condition at infinity~\cite{leaver1985,leaver1990,pani}.
The locations $r_j$ of its finite coefficient singularities are obtained from the common denominator of the reduced coefficients, including all real and complex roots.
The horizon expansion is written in the coordinate
\begin{equation}
 z=\frac{r-r_+}{r-r_0},\qquad r_0<r_+,
 \label{eq:qnm-series-coordinate}
\end{equation}
which maps the outer horizon to zero and infinity to unity.
For each parity and background, the real shift $r_0$ is chosen using the complete set of finite singularities.
The condition $\lvert(r_j-r_+)/(r_j-r_0)\rvert>1$ is then checked for every $r_j\ne r_+$, ensuring that all other finite coefficient singularities lie outside the unit disk.
Factoring out the endpoint behavior derived in Sec.~\ref{sec:qnm-boundary} leaves the horizon expansion
\begin{equation}
 u_\pm(r)=e^{i\omega r}
 \left(\frac{r-r_0}{r_+}\right)^{2iM\omega-d_\pm}
 z^{-i\omega/F'(r_+)}\sum_{j=0}^{\infty}a_j^{(\pm)}z^j.
 \label{eq:qnm-frobenius}
\end{equation}

Substitution of Eq.~\eqref{eq:qnm-frobenius} into Eq.~\eqref{eq:qnm-rational-radial-equation}, followed by clearing denominators and equating powers of $z$, gives a finite-term recurrence.
This step uses the complete reduced coefficients, including the factors associated with the other finite singularities.
Successive Gaussian elimination~\cite{leaver1990} reduces the recurrence to the three-term relation
\begin{equation}
 A_j a_{j+1}+B_j a_j+C_j a_{j-1}=0,\qquad j\ge0,
 \label{eq:qnm-recurrence}
\end{equation}
with $a_{-1}=0$ and the normalization $a_0=1$.
The parity label is suppressed, and the reduced recurrence coefficients depend on the frequency, multipole, and background parameters.
Compatibility of the horizon solution with the outgoing condition requires the minimal solution of this recurrence, giving the characteristic equation in compact continued-fraction notation,
\begin{equation}
 B_0-\frac{A_0C_1}{B_1-}\;\frac{A_1C_2}{B_2-}\;
 \frac{A_2C_3}{B_3-}\;\cdots=0.
 \label{eq:qnm-continued-fraction}
\end{equation}
The QNM frequencies are obtained by truncating the continued fraction at finite depth and numerically finding the zeros of the left-hand side of Eq.~\eqref{eq:qnm-continued-fraction} in the complex $\omega$ plane.

The matrix method solves Eq.~\eqref{eq:qnm-normalized-radial-equation} for the normalized amplitude $\Psi_\pm$ by global interpolation~\cite{lin-qian2017,lin-qian2019}.
The exterior is compactified using
\begin{equation}
 x=1-\frac{r_+}{r},\qquad 0\le x\le1,
 \label{eq:qnm-matrix-coordinate}
\end{equation}
which maps the outer horizon to zero and spatial infinity to unity.
The ingoing and outgoing asymptotic factors derived in Sec.~\ref{sec:qnm-boundary} are extracted before discretization, giving
\begin{equation}
 \Psi_\pm(r)=e^{i\omega r}
 \left(\frac{r}{r_+}\right)^{2iM\omega}
 x^{-i\omega/F'(r_+)}\frac{\chi_\pm(x)}{x(1-x)},
 \label{eq:qnm-matrix-ansatz}
\end{equation}
where $\chi_\pm$ is the remaining radial amplitude multiplied by $x(1-x)$ and obeys the homogeneous endpoint conditions $\chi_\pm(0)=\chi_\pm(1)=0$.
The remaining function is sampled at $N$ equally spaced nodes $x_i=(i-1)/(N-1)$, $i=1,\ldots,N$, including both endpoints.
The nodal values determine the Lagrange interpolant,
\begin{equation}
 \chi_\pm(x)\simeq\sum_{j=1}^{N}\chi_\pm(x_j)L_j(x),\qquad
 L_j(x)=\prod_{\substack{k=1\\k\ne j}}^{N}
              \frac{x-x_k}{x_j-x_k}.
 \label{eq:qnm-matrix-interpolation}
\end{equation}
Differentiating the basis polynomials gives the first- and second-derivative matrices, which express derivatives with respect to $x$ in terms of the nodal amplitudes.
Substitution into the transformed radial equation at the interior nodes, followed by elimination of the fixed endpoint values, yields $\mathsf M_\pm(\omega)\boldsymbol\chi_\pm=0$.
The vector $\boldsymbol\chi_\pm$ contains the $N-2$ interior amplitudes, while $\mathsf M_\pm$ is a quadratic polynomial in $\omega$ with frequency-independent coefficient matrices.
The boundary-value problem thus reduces to the spectral condition
\begin{equation}
 \det\mathsf M_\pm(\omega)=0,
 \label{eq:qnm-matrix-determinant}
\end{equation}
whose complex roots give the QNM frequencies.
The following subsection compares the resulting frequencies and examines their dependence on the core scale.

\suppressfloats[t]
\begin{figure}[t]
 \centering
 \includegraphics[width=\columnwidth]{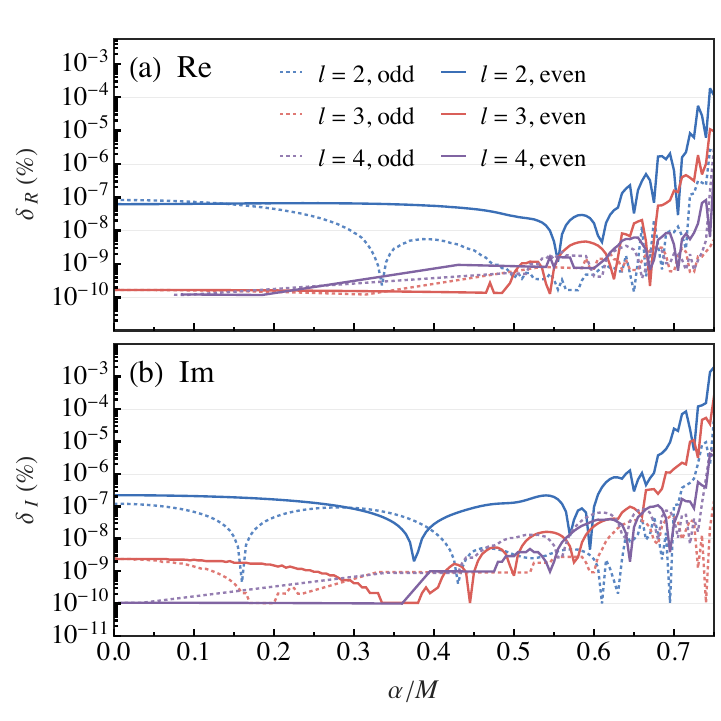}
 \caption{Percentage discrepancies between the continued-fraction and matrix frequencies for the fundamental modes.
 Panels (a) and (b) show the real and imaginary components, respectively, using logarithmic vertical scales.}
 \label{fig:qnm-method-error}
\end{figure}

\begin{figure}[t]
 \centering
 \includegraphics[width=\columnwidth]{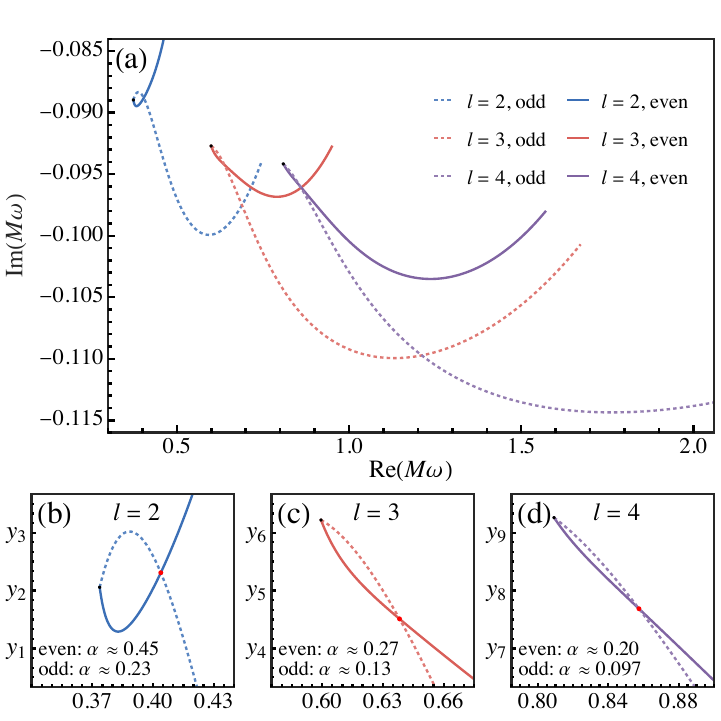}
 \caption{Panel (a) shows the fundamental gravitational QNMs of the regular black hole.
Panels (b)--(d) resolve the starting points and crossings for $l=2,3,4$.
Black and red dots mark the Schwarzschild frequencies and subsequent crossings, respectively.
$(y_1,y_2,y_3)=(-0.08966,-0.08900,-0.08834)$;
$(y_4,y_5,y_6)=(-0.09470,-0.09380,-0.09290)$;
$(y_7,y_8,y_9)=(-0.09674,-0.09560,-0.09446)$.}
 \label{fig:qnm-trajectories}
\end{figure}

\subsection{Numerical results}
\label{sec:qnm-spectra}
Using the decoupled master equations in Sec.~\ref{sec:masters}, we test whether the odd- and even-parity gravitational QNMs remain isospectral at finite core scale by comparing their frequencies at the same mass, core scale, and multipole.
The horizon condition for the metric function in Eq.~\eqref{eq:hayward-F} gives the nonextremal range $0\le\alpha/M<4/(3\sqrt{3})\simeq0.7698$.
Within this range, we compute the fundamental modes ($n=0$) for $l=2,3,4$, using continued-fraction depth $N_{\mathrm{CF}}=60$ and $N=40$ matrix interpolation nodes.

\begin{samepage}
We first assess the agreement between the two numerical methods.
Taking the real part as an example, we define the percentage discrepancy as
\begin{equation}
 \delta_R=\frac{|\omega_R^{\mathrm{CFM}}-\omega_R^{\mathrm{MM}}|}
 {|\omega_R^{\mathrm{MM}}|}\times100\%,
 \label{eq:qnm-percentage-discrepancy}
\end{equation}
where we write $\omega=\omega_R+i\omega_I$, and the superscripts CFM and MM denote the continued-fraction and matrix methods, respectively.
The imaginary parts are compared analogously.
\end{samepage}
As shown in Fig.~\ref{fig:qnm-method-error}, the discrepancies are generally below $10^{-7}\%$ for $\alpha/M\lesssim0.55$; their maxima over the full interval are $1.86\times10^{-4}\%$ and $1.95\times10^{-3}\%$ in the real and imaginary parts, respectively, both for the even-parity $l=2$ mode near the upper endpoint.
The growth toward this endpoint is consistent with the approach to extremality: the horizons draw together, $F'(r_+)$ decreases toward zero, and nearby multipole-dependent singularities of Eq.~\eqref{eq:qnm-rational-radial-equation} move closer to the outer horizon, making the horizon expansion and global interpolation more demanding.
We use the matrix frequencies below; Fig.~\ref{fig:qnm-trajectories} shows the trajectories of the fundamental QNMs in the complex frequency plane.

All six modes have $M\omega_I<0$ throughout the computed interval and hence describe decaying linear modes.
Their oscillation frequencies increase monotonically with the core scale, with a markedly stronger shift at higher $l$.
For $l=2$ at $\alpha/M=0.6$, the odd- and even-parity oscillation frequencies exceed their Schwarzschild values by approximately $69\%$ and $17\%$, respectively.
The increasing displacement from $l=2$ to $l=4$ in Fig.~\ref{fig:qnm-trajectories}(a) has a dynamical origin.
Equations~\eqref{eq:component-odd-coefficients} and~\eqref{eq:master-k1} contain the combination $\eta\mu=\alpha^2(l-1)(l+2)/r^2$.
At fixed exterior radius and nonzero core scale, the large-$\lambda$ limits $\gamma\simeq6\eta\lambda$ and $k_1\simeq6\eta(1-6\eta F)\lambda$ give, from Eqs.~\eqref{eq:odd-potential} and~\eqref{eq:even-potential},
\begin{equation}
 V_-(r)\simeq\frac{6\eta F\lambda^2}{r^2(1-6\eta F)},\qquad
 V_+(r)\simeq\frac{3\eta F\lambda^2}{2r^2(1-6\eta F)}.
 \label{eq:qnm-large-lambda-potentials}
\end{equation}
This $O(\eta\lambda^2)$ enhancement comes from the curvature couplings in the pure gravity perturbation equations.
It provides a mechanism for the strong multipole dependence, beyond the metric dependence of minimally coupled scalar test-field spectra~\cite{flachi-lemos2013}.
The gravitational frequencies thus probe the dynamics sustaining the regular vacuum geometry, as anticipated at the beginning of this section.

The parity degeneracy at the Schwarzschild point is lifted for nonzero core scale, with the odd-parity oscillation frequency exceeding the even-parity value at each positive $\alpha/M$ studied.
This stronger odd-parity response is consistent with the fourfold contrast between the leading potential terms in Eq.~\eqref{eq:qnm-large-lambda-potentials}, $V_-/V_+\to4$ in the large-$\lambda$ limit.
The damping rates evolve nonmonotonically in both sectors.
For $l=2$, the odd-parity mode initially becomes less damped, then more damped, before turning again toward slower decay; the even-parity mode first becomes slightly more damped and subsequently turns toward longer lifetimes.
At $\alpha/M=0.6$, the $l=2$ odd-parity mode decays approximately $12\%$ faster than its Schwarzschild counterpart, whereas the even-parity mode decays $2.6\%$ more slowly.
For $l=3,4$, both parities initially become more strongly damped, but their decay rates decrease after reaching a maximum.
This late decrease accompanies the falling surface gravity as extremality is approached.

The different initial directions and curvatures of the parity trajectories produce a loop between the Schwarzschild point and a second intersection for each $l$, resolved in Fig.~\ref{fig:qnm-trajectories}(b)--(d).
The even-parity core scale is about twice the odd-parity scale at these crossings.
This approximate relation is consistent with the quadratic core-scale dependence and the factor of four between the leading parity terms.
The crossing scales also decrease with $l$, as expected when the perturbation strength grows with $\eta\mu\sim(\alpha l/r)^2$.
These intersections constitute a parameter--parity degeneracy in single-mode black-hole spectroscopy: even at fixed mass and multipole, one complex frequency can correspond to an even-parity mode at a larger core scale or an odd-parity mode at a smaller one.
Parity-resolved information can distinguish these alternatives, while measurements of several multipoles can break the degeneracy through their different crossing scales and the requirement of a common $\alpha/M$.

\section{Conclusions and outlook}
\label{sec:conclusions}
We have constructed a four-dimensional pure-gravity theory admitting exact regular vacuum black holes and explicit exterior perturbations by pairing a curvature-dependent Gauss--Bonnet coupling with the sectional curvature of the nearby stationary two-plane.
A key lesson is that theories sharing a spherical vacuum reduction can yield distinct nonspherical dynamics: stationarity removes plane tilts at first order, preserving the background, while the second-order tilt response enters the quadratic action and fixes the perturbation equations.
Exact at finite core scale, field-equation elimination and quadratic-action reduction both yield one decoupled second-order master equation per parity for $l\ge2$, sharing a multipole-dependent tortoise coordinate and recovering Einstein gravity and Schwarzschild isospectrality as $\alpha\to0$.

Cross-validated continued-fraction and matrix calculations across the nonextremal range reveal pronounced breaking of Schwarzschild isospectrality in the fundamental spectrum, while all computed modes ($l=2,3,4$) decay ($M\omega_I<0$) with no sign of fundamental-mode instability.
Oscillation frequencies rise monotonically with $\alpha/M$, with larger shifts in the odd sector and at higher $l$---for instance, at $l=2$ and $\alpha/M=0.6$, the odd- and even-parity shifts reach roughly $69\%$ and $17\%$---while damping rates vary nonmonotonically.
Physically, this breaking stems from the asymmetric entry of the higher-curvature nonpolynomial and Gauss--Bonnet couplings---the sectional curvature is unperturbed at linear order for odd parity but excited for even parity---which deforms the potentials unequally despite their shared tortoise coordinate, yielding a fourfold large-multipole contrast consistent with the stronger odd-parity shift.
Opposite-parity trajectories also cross at distinct core scales ($\alpha_{\mathrm{even}}\approx 2\alpha_{\mathrm{odd}}$), creating a single-mode parameter--parity degeneracy breakable via parity resolution or measurements of several multipoles and showing how gravitational spectra probe regular-black-hole dynamics beyond the metric.

Several observational and theoretical directions follow.
For black-hole spectroscopy~\cite{lvk2026,franchini2026,dyer2026}, our master equations enable multimode constraints on $\alpha/M$ and extensions to higher overtones, near-extremal regimes, excitation amplitudes, mode resonances~\cite{motohashi2025,yang2025,oshita2025}, and quadratic QNMs~\cite{bourg2025,fransen2025}.
Structurally, the stationary-plane prescription could in principle extend to other regular vacuum couplings in Ref.~\cite{bcr} and the nonradiative $l=0,1$ sectors, while recent Kerr--Newman perturbation breakthroughs~\cite{hintz-kn2026,destounis-kn2026,motohashi-kn2026,yoshida-kn2026,zhao-kn2026,gray-kn2026} motivate analogous reductions for rotating regular vacuum geometries.
Finally, well-posedness and potential extra degrees of freedom beyond the spherical exterior remain open, especially in the flat-spacetime limit where the curvature gap selecting the stationary plane vanishes.

\begingroup
\makeatletter
\def\section{\par\nobreak\vspace*{16pt}\@startsection{section}{1}{\z@}{0pt}{14pt}{\normalfont\small\bfseries\centering}}
\makeatother
\begin{acknowledgments}
The authors thank J. Z. Liu for inspiring this work.
This work is supported in part by the National Natural Science Foundation of China (Grant Nos. 12605108, 12547147, 12475056, and 12247101), the Fundamental Research Funds for the Central Universities under Grant Nos. lzujbky-2024-jdzx06 and lzujbky-2025-jdzx07, Gansu Province's Top Leading Talent Support Plan, the Natural Science Foundation of Gansu Province (Nos. 22JR5RA389 and 25JRRA799), the ``111 Center'' (Grant No. B20063), and the China Postdoctoral Science Foundation (Grant No. 2025M783393).
\end{acknowledgments}
\endgroup

\appendix
\onecolumngrid
\clearpage

\section{Metric variation of the action}
\label{app:metric-variation}

In this appendix, we vary the action in Eq.~\eqref{act} with respect to the inverse metric $g^{\mu\nu}$ to obtain the vacuum field equations in Eq.~\eqref{field}.
Let $u^{\mu}$ and $v^{\mu}$ be spacelike unit vectors spanning the stationary plane $\Pi$, with $u^{\mu}u_{\mu}=v^{\mu}v_{\mu}=1$ and $u^{\mu}v_{\mu}=0$.
On the spherical background, they may be chosen as $u^{\mu}=r^{-1}(\partial_\theta)^{\mu}$ and $v^{\mu}=(r\sin\theta)^{-1}(\partial_\phi)^{\mu}$.
The associated projector $s^{\mu\nu}$ and its antisymmetrized product $Q^{\mu\nu\rho\sigma}$ give the sectional curvature in Eq.~\eqref{eq:sectional} as
\begin{equation}
 s^{\mu\nu}=u^{\mu}u^{\nu}+v^{\mu}v^{\nu},\qquad
 Q^{\mu\nu\rho\sigma}=\frac{1}{4}(s^{\mu\rho}s^{\nu\sigma}-s^{\mu\sigma}s^{\nu\rho}),\qquad
 P=Q^{\mu\nu\rho\sigma}R_{\mu\nu\rho\sigma}.
\end{equation}
Stationarity eliminates the effect of the plane tilt at first order.
We may therefore evaluate the first variation with $u,v$ held fixed at their values in the unvaried metric, in which they are orthonormal.
They need not remain orthonormal in the varied metric; the variation of the denominator in Eq.~\eqref{eq:sectional} accounts for the change in their inner products and gives
\begin{equation}
 \delta P=Q^{\mu\nu\rho\sigma}\delta R_{\mu\nu\rho\sigma}+P s_{\mu\nu}\delta g^{\mu\nu}.
 \label{eq:dp}
\end{equation}

At fixed metric, the curvature derivatives of the Lagrangian and the Gauss--Bonnet density are
\begin{equation}
 \begin{gathered}
 Z^{\mu\nu\rho\sigma}\equiv\frac{\partial\mathcal L}{\partial R_{\mu\nu\rho\sigma}},
 \qquad
 J^{\mu\nu\rho\sigma}\equiv\frac{\partial\GB}{\partial R_{\mu\nu\rho\sigma}},\\
 J^{\mu\nu\rho\sigma}=2R^{\mu\nu\rho\sigma}
 -4\bigl(g^{\mu[\rho}R^{\sigma]\nu}-g^{\nu[\rho}R^{\sigma]\mu}\bigr)
 +2R\,g^{\mu[\rho}g^{\sigma]\nu}.
 \end{gathered}
\end{equation}
The differential Bianchi identity gives $\nabla_{\mu}J^{\mu\nu\rho\sigma}=0$~\cite{pad}.
The explicit derivatives of $R$ and $\GB$ in Eq.~\eqref{act} are taken at fixed $P$.
For the contribution through Eq.~\eqref{eq:dp}, we differentiate $\mathcal L$ with respect to $P$ while holding $R$ and $\GB$ fixed.
Using $\xi'(P)$ and combining the three contributions gives
\begin{equation}
 \begin{aligned}
 \frac{\partial\mathcal L}{\partial P}
 &=\frac{2\alpha^2(R-6P)}{(1-\alpha^2P)^3}+\xi'(P)\GB
   =\frac{\alpha^2(4PR-24P^2-\GB)}{2P(1-\alpha^2P)^3},\\
 Z^{\mu\nu\rho\sigma}
 &=\frac{g^{\mu[\rho}g^{\sigma]\nu}}{(1-\alpha^2P)^2}
   +\xi(P)J^{\mu\nu\rho\sigma}
   +\frac{\alpha^2(4PR-24P^2-\GB)}{2P(1-\alpha^2P)^3}\,Q^{\mu\nu\rho\sigma}.
 \end{aligned}
 \label{eq:momentum}
\end{equation}

The contraction of $2Q_{\mu}{}^{\rho\sigma\kappa}$ with the Riemann tensor has tangential block $P s_{\mu\nu}$ by Eq.~\eqref{eq:sectional}.
A normal index in $\mu$ gives zero by projection, and a normal index in $\nu$ gives zero by stationarity under independent tilts of $u$ and $v$.
For the explicit metric derivative, we hold the covariant Riemann components $R_{\rho\sigma\kappa\tau}$ fixed.
The plane contraction determines the contribution from $P$ in Eq.~\eqref{eq:dp}.
Adding the explicit metric derivatives of $R$ and $\GB$ gives
\begin{equation}
 \begin{aligned}
 2Q_{\mu}{}^{\rho\sigma\kappa}R_{\nu\rho\sigma\kappa}=P s_{\mu\nu},\quad\quad
 \frac{\partial\mathcal L}{\partial g^{\mu\nu}}=2Z_{\mu}{}^{\rho\sigma\kappa}R_{\nu\rho\sigma\kappa}.
 \end{aligned}
 \label{eq:metric-derivative}
\end{equation}
Varying the metric that lowers the first index of the Riemann tensor subtracts one curvature contraction from the explicit metric variation in Eq.~\eqref{eq:metric-derivative},
\begin{equation}
 \begin{aligned}
 Z^{\mu\nu\rho\sigma}\delta R_{\mu\nu\rho\sigma}
 &=Z_{\mu}{}^{\nu\rho\sigma}\delta R^{\mu}{}_{\nu\rho\sigma}
   -Z_{\mu}{}^{\rho\sigma\kappa}R_{\nu\rho\sigma\kappa}\,\delta g^{\mu\nu},\\
 \delta\mathcal L
 &=2Z_{\mu}{}^{\rho\sigma\kappa}R_{\nu\rho\sigma\kappa}\,\delta g^{\mu\nu}+Z^{\mu\nu\rho\sigma}\delta R_{\mu\nu\rho\sigma}=Z_{\mu}{}^{\rho\sigma\kappa}R_{\nu\rho\sigma\kappa}\,\delta g^{\mu\nu}
    +Z_{\mu}{}^{\nu\rho\sigma}\delta R^{\mu}{}_{\nu\rho\sigma}.
 \end{aligned}
 \label{eq:lagrangian-variation}
\end{equation}
In Eq.~\eqref{eq:lagrangian-variation}, the curvature term contains derivatives of the metric variation.
The Palatini identity expresses this curvature variation in terms of the connection variation,
\begin{equation}
 \delta R^{\mu}{}_{\nu\rho\sigma}=2\nabla_{[\rho}\delta\Gamma^{\mu}{}_{\sigma]\nu}.
\end{equation}
The connection variation itself contains one derivative of the metric variation.
Two integrations by parts therefore move the derivatives onto $Z^{\mu\nu\rho\sigma}$, with the boundary terms vanishing for compactly supported variations~\cite{pad}.
\begin{equation}
 \int \dd^4x\,\sqrt{-g}\,Z_{\mu}{}^{\nu\rho\sigma}\delta R^{\mu}{}_{\nu\rho\sigma}
 =-2\int \dd^4x\,\sqrt{-g}\,
       \bigl(\nabla^{\rho}\nabla^{\sigma} Z_{\mu\rho\sigma\nu}\bigr)\delta g^{\mu\nu}.
 \label{eq:integrated-curvature-variation}
\end{equation}
The action also receives a contribution from $\mathcal L\,\delta\sqrt{-g}$, with
\begin{equation}
 \delta\sqrt{-g}=-\tfrac12\sqrt{-g}\,g_{\mu\nu}\delta g^{\mu\nu}.
 \label{eq:volume-variation}
\end{equation}
This volume term combines with the explicit metric term in Eq.~\eqref{eq:lagrangian-variation} and the integrated curvature term in Eq.~\eqref{eq:integrated-curvature-variation} to give
\begin{equation}
 \delta\mathcal S=\int \dd^4x\,\sqrt{-g}
 \left[
 Z_{\mu}{}^{\rho\sigma\kappa}R_{\nu\rho\sigma\kappa}-2\nabla^{\rho}\nabla^{\sigma} Z_{\mu\rho\sigma\nu}
 -\tfrac12 g_{\mu\nu}\mathcal L
 \right]\delta g^{\mu\nu}.
 \label{eq:app-action-variation}
\end{equation}
Since the metric variation is arbitrary in the interior, stationarity of the action requires the coefficient of $\delta g^{\mu\nu}$ to vanish.
This yields the vacuum field equations $\EE_{\mu\nu}=0$ in Eq.~\eqref{field}.

\clearpage

\section{Spherical vacuum solution}
\label{app:spherical-vacuum}

In this appendix, we evaluate the four-dimensional vacuum equations on the spherical metric in Eq.~\eqref{eq:hayward}.
The angular plane defines $P$, and the required curvature quantities are
\begin{equation}
 \begin{gathered}
 P=\frac{1-F}{r^2}=\frac{2M}{r^3+2M\alpha^2},\\[4pt]
 R=-F''-\frac{4F'}r+\frac{2(1-F)}{r^2},\\[4pt]
 \GB=\frac{4}{r^2}\bigl[(F')^2-(1-F)F''\bigr],
 \end{gathered}
 \label{eq:background-curvatures}
\end{equation}
where primes denote radial derivatives.
We separate the contribution from the variation of $P$ from the remaining Ricci and Gauss--Bonnet terms,
\begin{equation}
 E_{\mu\nu}=E^{(P)}_{\mu\nu}+E^{(0)}_{\mu\nu}.
 \label{eq:background-field-split}
\end{equation}
The first contribution is generated by the $Q^{\mu\nu\rho\sigma}$ term in Eq.~\eqref{eq:momentum}.
Its coefficient and the radial derivative of the coupling evaluate to
\begin{equation}
 \frac{\alpha^2(4PR-24P^2-\GB)}{2P(1-\alpha^2P)^3}
 =-\frac{36M\alpha^2}{r^3},\qquad
 \frac{\dd\xi(P(r))}{\dd r}
 =\frac{3\alpha^2}{2r}\left(1+\frac{2M\alpha^2}{r^3}\right)^2.
 \label{eq:background-coupling}
\end{equation}
Using the divergence-free property of $J^{\mu\nu\rho\sigma}$ and the four-dimensional Gauss--Bonnet identity~\cite{lovelock1971},
\begin{equation}
 \nabla_{\mu}J^{\mu\nu\rho\sigma}=0,
 \qquad
 J_{\mu}{}^{\rho\sigma\kappa}R_{\nu\rho\sigma\kappa}=\frac12 g_{\mu\nu}\GB,
 \label{eq:background-GB-identities}
\end{equation}
the field equations take the form
\begin{align}
 E^{(P)}_{\mu\nu}
 &=-36M\alpha^2\left[
   \frac{Q_{\mu}{}^{\rho\sigma\kappa}R_{\nu\rho\sigma\kappa}}{r^3}
   -2\nabla^{\rho}\nabla^{\sigma}
       \left(\frac{Q_{\mu\rho\sigma\nu}}{r^3}\right)
   \right],\label{eq:splitvac}\\
 E^{(0)}_{\mu\nu}
 &=\frac{G_{\mu\nu}+3\alpha^2P^2g_{\mu\nu}}
         {(1-\alpha^2P)^2}
   -2J_{\mu\rho\sigma\nu}\nabla^{\rho}\nabla^{\sigma}\xi
   +(g_{\mu\nu}\Box-\nabla_{\mu}\nabla_{\nu})
        (1-\alpha^2P)^{-2},\label{eq:splitvac-zero}
\end{align}
where $G_{\mu\nu}$ is the Einstein tensor and $\Box=\nabla^{\rho}\nabla_{\rho}$.
The angular projector has only two nonzero mixed components,
\begin{equation}
 s^\theta{}_\theta=s^\phi{}_\phi=1,
 \qquad
 Q_{\mu\nu\rho\sigma}=\frac14(s_{\mu\rho}s_{\nu\sigma}-s_{\mu\sigma}s_{\nu\rho}).
 \label{eq:background-projector}
\end{equation}
Substituting this projector into Eqs.~\eqref{eq:splitvac} and~\eqref{eq:splitvac-zero} and evaluating the covariant derivatives gives
\begin{equation}
 \begin{aligned}
 E^{(P)t}{}_t&=E^{(0)t}{}_t=0,&\qquad
 E^{(P)r}{}_r&=-E^{(0)r}{}_r=\frac{36M\alpha^2F}{r^5},\\[4pt]
 E^{(P)\theta}{}_\theta&=-\frac{18M\alpha^2}{r^5}(1+2F-rF'),&
 E^{(0)\theta}{}_\theta&=\frac{54M\alpha^2}{r^5}
 \left[F+\frac{\alpha^2(1-F)^2}{r^2}\right].
 \end{aligned}
 \label{eq:eplane}
\end{equation}
The temporal and radial equations vanish immediately.
Differentiating the metric function yields
\begin{equation}
 1+2F-rF'
 =3\left[F+\frac{\alpha^2(1-F)^2}{r^2}\right],
 \label{eq:background-cancellation}
\end{equation}
so the two angular contributions cancel as well.
Spherical symmetry fixes the other angular component, and spherical symmetry together with time reflection eliminates all off-diagonal components.
The full four-dimensional vacuum equations are therefore satisfied on the domain specified in Sec.~\ref{sec:vacuum}.

\clearpage

\section{Quadratic action and constraint reduction}
\label{app:wave-coeff}

This appendix derives the master variables adopted in Sec.~\ref{sec:masters} from the quadratic gravitational action and recovers their radial equations by eliminating the constrained metric amplitudes.
We first examine how the stationary sectional curvature responds to a metric perturbation and how that response enters the second variation of the action.
The relevant two-plane is selected by the curvature of the metric itself.
Its orientation can therefore change under a metric perturbation.
Accounting for this geometric response is essential to the second variation.
The derivative structure of the resulting quadratic action then identifies the master variable in each parity sector.

We consider the four-dimensional action
\begin{equation}
 \mathcal S=\int\dd^4x\,\sqrt{-g}\,\mathcal L,\qquad
 \mathcal L=\frac{R-6\alpha^2P^2}{(1-\alpha^2P)^2}+\xi(P)\GB,
 \label{eq:appC-action}
\end{equation}
where $\alpha$ is a length scale and
\begin{equation}
 \begin{aligned}
\GB&=R_{\mu\nu\rho\sigma}R^{\mu\nu\rho\sigma}-4R_{\mu\nu}R^{\mu\nu}+R^2,\\
 \xi(P)&=\frac{\alpha^2}{4}\left[
 2\ln\frac{1-\alpha^2P}{\alpha^2P}
 -\frac{2}{1-\alpha^2P}-\frac{1}{(1-\alpha^2P)^2}\right].
 \end{aligned}
 \label{eq:appC-coupling}
\end{equation}
The expansion is taken about the spherical vacuum background
\begin{equation}
 \dd\bar s^2=-F\,\dd t^2+\frac{\dd r^2}{F}+r^2\dd\Omega^2,\qquad
 F=1-\frac{2Mr^2}{r^3+2M\alpha^2},\qquad
 \bar P=\frac{1-F}{r^2},
 \label{eq:appC-background}
\end{equation}
with $\dd\Omega^2=\dd\theta^2+\sin^2\theta\,\dd\phi^2$.
We work in the black-hole exterior, where $0<\alpha^2\bar P<1$ for $\alpha>0$, and write
\begin{equation}
 g_{\mu\nu}=\bar g_{\mu\nu}+\varepsilon h_{\mu\nu},\qquad
 \mathcal S^{(2)}=[\mathcal S]_2.
 \label{eq:appC-expansion}
\end{equation}
For any quantity $A$ evaluated on the perturbed metric, we write the expansion
\begin{equation*}
 A(\varepsilon)=[A]_0+\varepsilon[A]_1+\varepsilon^2[A]_2+\mathcal O(\varepsilon^3).
\end{equation*}
The notation $[A]_i$ therefore denotes the coefficient of $\varepsilon^i$ in this expansion,
\begin{equation*}
 [A]_i=\frac{1}{i!}\left.\frac{\dd^i A}{\dd\varepsilon^i}\right|_{\varepsilon=0}.
\end{equation*}
In particular, the quadratic action $\mathcal S^{(2)}=[\mathcal S]_2$ includes the factor $1/2$ multiplying the second derivative of $\mathcal S$ with respect to $\varepsilon$.
On a vacuum background the first variation vanishes for compactly supported perturbations; the second variation supplies the action whose Euler equations govern linear perturbations.
Throughout this appendix, integrations by parts identify quadratic actions up to total derivatives in $t$ and $r$, with compactly supported variations determining the bulk equations.

\subsection{Curvature response of the stationary plane}

For a spacelike plane $\Pi$ spanned by $u,v$, the sectional curvature is
\begin{equation}
 k(\Pi)=\frac{R_{\mu\nu\rho\sigma}u^{\mu}v^{\nu}u^{\rho}v^{\sigma}}
 {(u\cdot u)(v\cdot v)-(u\cdot v)^2}.
 \label{eq:appC-sectional}
\end{equation}
On the spherical background the angular plane is stationary under infinitesimal tilts.
In a perturbed metric, $P$ is the curvature of the nearby stationary plane that reduces to this angular plane.
The difference between the angular curvature and the mixed angular--normal curvature controls its response.
Twice this difference is
\begin{equation}
 \Delta=\frac{2(1-F)}{r^2}+\frac{F'}r
       =\frac{6Mr^3}{(r^3+2M\alpha^2)^2}.
 \label{eq:gap}
\end{equation}
Thus $\Delta$ measures the tidal anisotropy that distinguishes the angular plane from neighboring planes.
It is nonzero at every finite exterior radius.

Let $\vartheta^I$ describe the four independent tilts and write $k=k(\varepsilon,\vartheta)$.
The condition selecting the plane is $k_{,I}=0$.
Its first variation determines the displacement algebraically:
\begin{equation}
 H_{IJ}\delta\vartheta^J=-\delta_g k_{,I},\qquad H_{IJ}=k_{,IJ}.
 \label{eq:tilt}
\end{equation}
Here $\delta_g$ changes the metric while holding the plane fixed, and the derivatives of $k$ are evaluated at the background metric and angular plane.
In an orthonormal frame, the eigenvalues of the tilt Hessian have magnitude $\Delta$, so the displacement is fixed by the metric perturbation.
Eliminating it gives
\begin{equation}
 \left.\frac{\dd^2P}{\dd\varepsilon^2}\right|_0
 =k_{,\varepsilon\varepsilon}
  -k_{,\varepsilon I}(H^{-1})^{IJ}k_{,J\varepsilon}.
 \label{eq:stationary-second}
\end{equation}
The first term is the curvature variation at a fixed plane; the second accounts for the change of its orientation.
Stationarity removes the displacement from the first variation, but not from the second.

To track its contribution to the action, set $P_i=[P]_i$ and introduce the curvature densities
\begin{equation}
 v=\sqrt{-g},\qquad A_R=vR,\qquad A_G=v\GB.
 \label{eq:appC-densities}
\end{equation}
The complete quadratic expansion is
\begin{equation}
 \begin{aligned}
 \mathcal S^{(2)}=\int\dd^4x\,\bigg\{
 &\frac{[A_R]_2-6\alpha^2P^2[v]_2}{(1-\alpha^2P)^2}+\xi[A_G]_2
 +P_1\bigg[\frac{2\alpha^2}{(1-\alpha^2P)^3}\big([A_R]_1-6P[v]_1\big)+\xi_{,P}[A_G]_1\bigg]\\[3pt]
 &+[v]_0\bigg(P_2+\tfrac12P_1^2\partial_P\bigg)
 \frac{\alpha^2(4PR-24P^2-\GB)}{2P(1-\alpha^2P)^3}\bigg\}.
 \end{aligned}
 \label{eq:even-source-density}
\end{equation}

All unvaried quantities in this expression are evaluated on the background.
The derivative $\partial_P$ acts on the fraction to its right at fixed $R$ and $\GB$.
The first two terms contain the curvature and volume variations at fixed $P$.
The term proportional to $P_1$ couples it to their first variations, while the last term includes both $P_2$ and the response quadratic in $P_1$.
This separation makes explicit where the motion of the stationary plane enters.

For the angular decomposition, take a real harmonic $Y=Y_{lm}(\theta,\phi)$ normalized by $\int Y^2\dd\Omega=1$ and set $\lambda=l(l+1)$, with $l\ge2$.
We retain $\mu=\lambda-2$ throughout this appendix; expressions containing $\mu$ are therefore equivalent to those written with $\lambda-2$ in Sec.~\ref{sec:masters}.
The unit-sphere metric is $\Omega_{AB}$ and its covariant derivative is $D_A$.
We use~\cite{mp}
\begin{equation}
 S_\theta=-\frac{\partial_\phi Y}{\sin\theta},\qquad
 S_\phi=\sin\theta\,\partial_\theta Y,\qquad
 Y_{AB}=D_AD_BY+\frac\lambda2\Omega_{AB}Y.
 \label{eq:second-variation-tensor-harmonic}
\end{equation}
We retain the background notation of the main text,
\begin{equation}
 b=1-F,\qquad \eta=\frac{\alpha^2}{r^2}.
 \label{eq:second-variation-abbreviations}
\end{equation}
Dots and primes denote derivatives with respect to $t$ and $r$.
The amplitudes in the quadratic actions are real functions of $t,r$; their equations are compared with Sec.~\ref{sec:masters} using the Fourier dependence $e^{-i\omega t}$.
The coefficients $\gamma$ and $k_1$ retain their definitions in Eqs.~\eqref{eq:component-odd-coefficients} and~\eqref{eq:master-k1}.

\subsection{Odd parity: auxiliary-field reduction}

In the odd-parity sector, we construct the master variable from the derivative terms in the quadratic action and then eliminate the two metric amplitudes.
In Regge--Wheeler gauge, the nonzero odd metric components are
\begin{equation}
 h_{tA}=h_0(t,r)S_A,\qquad h_{rA}=h_1(t,r)S_A.
 \label{eq:appC-odd-amplitudes}
\end{equation}
These perturbations mix angular and normal directions without changing the angular sectional curvature to first order: $P_1=0$.
They nevertheless affect the action through $P_2=\tfrac12\dd^2P/\dd\varepsilon^2|_0$.
Using the stationary-plane response and integrating over the sphere gives
\begin{equation}
 \frac1\lambda\int\!P_2\dd\Omega
 =\frac{\mu}{4r^4}\left(Fh_1^2-\frac{h_0^2}{F}\right)
   -\frac{F^2h_1^2}{r^4}+\frac{F\mu^2h_1^2}{2\Delta r^6}
 -\frac{\big[(\mu+2F)h_0+rF(\dot h_1-h_0')\big]^2}{2F\Delta r^6}.
 \label{eq:odd-plane}
\end{equation}

The terms containing $1/\Delta$ are the contribution from the change of plane orientation.
Their coefficient in the quadratic action follows by differentiating the Lagrangian with respect to $P$ at fixed $R$ and $\GB$:
\begin{equation}
 \frac{\partial\mathcal L}{\partial P}
 =\frac{\alpha^2(4PR-24P^2-\GB)}{2P(1-\alpha^2P)^3},\qquad
 \left.\frac{\partial\mathcal L}{\partial P}\right|_{\rm bg}
 =-\frac{36M\alpha^2}{r^3}.
 \label{eq:appC-curvature-coefficient}
\end{equation}
In the odd sector the $P_1$ terms in Eq.~\eqref{eq:even-source-density} vanish.
The term proportional to $P_2$ therefore contributes $r^2(\partial\mathcal L/\partial P)_{\rm bg} \int P_2\dd\Omega$ to the radial action density.
We evaluate the curvature and volume variations at fixed $P$ using the same odd-parity metric amplitudes and integrate them over the sphere.
Combining these terms with the $P_2$ contribution and integrating by parts in $t,r$ organizes the derivative terms into a single square, giving
\begin{equation}
 \frac{\mathcal S^{(2)}_-}{\lambda}
 =\int\dd t\,\dd r\left[
 \frac{h_0^2}{P_-}-\frac{h_1^2}{T_-}
 +\frac{(\zeta h_0-h_0'+\dot h_1)^2}{2(1-\eta b)^2}\right].
 \label{eq:oddact}
\end{equation}

The background coefficients are the same as in Sec.~\ref{sec:odd}:
\begin{equation}
 T_-=\frac{2r^2(1-\eta b)^2}{F\mu\gamma},\qquad
 P_-=\frac{2Fr^2(1-\eta b)^2}{\mu k_1},\qquad
 \zeta=\frac{2}{r}(1+3\eta\mu).
 \label{eq:appC-odd-weights}
\end{equation}
The time derivative occurs only through $\zeta h_0-h_0'+\dot h_1$; $h_0$ has no time derivative.
The stationary-plane response thus changes the coefficients of this derivative combination even though $P_1$ vanishes.

The derivative square in Eq.~\eqref{eq:oddact} provides a direct construction of the odd master variable.
Following the auxiliary-field method~\cite{defelice-suyama-tanaka,kms}, we introduce $u_-$ and replace this square by a term linear in the metric derivatives, obtaining the equivalent action
\begin{equation}
 \frac{\mathcal S^{(2)}_-}{\lambda}
 =\int\dd t\,\dd r\left[\frac{h_0^2}{P_-}-\frac{h_1^2}{T_-}
 +2u_-(\zeta h_0-h_0'+\dot h_1)-2(1-\eta b)^2u_-^2\right].
 \label{eq:odd-first-order-app}
\end{equation}
Variation with respect to the auxiliary field fixes it algebraically:
\begin{equation}
 u_-=\frac{\zeta h_0-h_0'+\dot h_1}{2(1-\eta b)^2}.
 \label{eq:odd-variable-construction}
\end{equation}
Substituting this expression into Eq.~\eqref{eq:odd-first-order-app} restores the original square, establishing the equivalence of the two actions.
With this normalization, the auxiliary field is precisely the master variable adopted in Sec.~\ref{sec:odd}.
Indeed, $1-\eta b=(1+2M\alpha^2/r^3)^{-1}$ on the background, so Fourier decomposition converts Eq.~\eqref{eq:odd-variable-construction} into the explicit definition~\eqref{eq:odd-variable}.
Keeping $u_-$ instead and integrating the terms containing $\dot h_1$ and $h_0'$ by parts makes both metric amplitudes algebraic, with equations
\begin{equation}
 h_0=-P_-(u_-'+\zeta u_-),\qquad h_1=-T_-\dot u_-.
 \label{eq:odd-elimination-app}
\end{equation}
These are the time-domain reconstruction relations corresponding to Eq.~\eqref{eq:odd-elimination-body}.
Substituting them into the action leaves
\begin{equation}
 \frac{\mathcal S^{(2)}_-}{\lambda}
 =\int\dd t\,\dd r\left[T_-\dot u_-^2-P_-(u_-'+\zeta u_-)^2-2(1-\eta b)^2u_-^2\right].
 \label{eq:odd-reduced}
\end{equation}
Variation with respect to $u_-$ gives
\begin{equation}
 T_-\ddot u_--\big[P_-(u_-'+\zeta u_-)\big]'+\zeta P_-(u_-'+\zeta u_-)+2(1-\eta b)^2u_-=0.
 \label{eq:odd-evolution-app}
\end{equation}
With the Fourier dependence $e^{-i\omega t}$, this is precisely Eq.~\eqref{eq:odd-evolution-body}.
Expanding the derivative square in the reduced action and integrating its cross term by parts gives the coefficient $U_-=2(1-\eta b)^2+\zeta^2P_--(\zeta P_-)'$ multiplying $-u_-^2$.
This is the coefficient entering the effective potential in Eq.~\eqref{eq:odd-liouville-body}.

\subsection{Even parity: constraint reduction}

In the even-parity sector, we obtain the master variable by requiring the lapse constraint derived from the quadratic action to determine $K$ algebraically.
The even perturbation in Regge--Wheeler gauge is specified by
\begin{equation}
 h_{tt}=FH_0Y,\qquad h_{tr}=H_1Y,\qquad
 h_{rr}=F^{-1}H_2Y,\qquad h_{AB}=r^2K\Omega_{AB}Y,
 \label{eq:appC-even-amplitudes}
\end{equation}
where $H_0,H_1,H_2,K$ depend on $t,r$.
Here the angular curvature already changes at first order:
\begin{equation}
 P_1=\frac{Y}{r^2}\left[F(H_2-rK')+\frac{\mu}{2}K\right].
 \label{eq:response}
\end{equation}
The combination $H_2-rK'$ couples the radial metric perturbation to the change in the radial profile of the angular metric.
Consequently, both the $P_1$ mixing terms and the $P_1^2$ term in Eq.~\eqref{eq:even-source-density} contribute, in addition to $P_2$.

To evaluate $P_2$, we use normal coordinates $x^2,x^3$ on the unit sphere, with $(x^0,x^1)=(t,r)$.
At a fixed angular plane,
\begin{equation}
 P_{\rm fix}=\frac{R_{2323}}{g_{22}g_{33}-g_{23}^2}.
 \label{eq:appC-fixed-plane}
\end{equation}
The tilt Hessian for a displacement along $\partial_i$ has diagonal entry $-\bar g_{ii}\Delta/r^2$.
Solving for the displacement gives
\begin{equation}
 \begin{aligned}
P_2={}&[P_{\rm fix}]_2+\frac{2}{r^6\Delta}
  \sum_{i=0}^{1}\bar g^{ii}
  \big[(R^{(1)}_{i3\,23})^2+(R^{(1)}_{2i\,23})^2\big],
 \end{aligned}
 \label{eq:even-p2}
\end{equation}

Here $R^{(1)}_{\mu\nu\rho\sigma}=[R_{\mu\nu\rho\sigma}]_1$ has all indices lowered.
The inverse orbit metric supplies the relative sign between temporal and radial tilts.
We insert the metric amplitudes and both curvature responses into Eq.~\eqref{eq:even-source-density}, combining the $P_2$ contribution with the terms linear and quadratic in $P_1$.
After integration by parts on the unit sphere, the angular derivative terms are reduced using~\cite{mp}
\begin{equation}
 \int D_AYD^AY\,\dd\Omega=\lambda,\qquad
 \int Y_{AB}Y^{AB}\,\dd\Omega=\frac{\lambda \mu}{2}.
 \label{eq:appC-angular-norms}
\end{equation}
Performing the angular integrals and integrating by parts in $t,r$ leaves a sum of bilinear terms in the four metric amplitudes and their first derivatives.
Grouping these terms by their amplitude pairs gives
\begin{equation}
 \mathcal S^{(2)}_+=\int\dd t\,\dd r\,(1-\eta b)^{-2}\sum_{i\le k}B_{ik},
 \qquad i,k\in\{0,1,2,K\}.
 \label{eq:even-full-action}
\end{equation}
Each pair is counted once.
The subscripts identify the coupled amplitudes, and the coefficient functions are
\begin{equation}
 \sigma=1+3\eta(\mu-2b),\qquad
 \beta=1+F-3\eta b(1+3F),\qquad
 \kappa=3\eta\mu\big[\mu-2+4F+6\eta b(\mu+1+F)\big].
 \label{eq:appC-even-coefficients}
\end{equation}
The quadratic terms are
\begin{align}
 B_{00}&=B_{01}=0,\\*
 B_{02}&=-\tfrac12[\lambda+2-6\eta b(1+F)]H_0H_2
            -rFH_0 H_2',\\
 B_{0K}&=-\tfrac \mu 2(\sigma+6\eta)H_0K-r^2FH_0'K'+\tfrac r2(-1+3F+3\eta b^2)H_0K',\\
 B_{11}&=\tfrac{\lambda}{2}H_1^2,\qquad B_{12}=2r H_1\dot H_2,\displaybreak[1]\\
 B_{1K}&=2r^2\dot H_1K'
           +\tfrac r F[b(1-3\eta b)-2F]H_1\dot K,\\
 B_{22}&=\tfrac12[1-3\eta b(1+F)] H_2^2,\displaybreak[1]\\
 B_{2K}&=\tfrac \mu 2\big[1+3\eta(\mu+2F)\big]H_2K-\tfrac{r\beta}{2}H_2K'-\tfrac{r^2}{F}\dot H_2\dot K,\\
 B_{KK}&=\tfrac{r^2}{2}(1-6\eta b)
          \big[F(K')^2-F^{-1}\dot K^2\big]-\tfrac{\kappa}{4}K^2 .
\end{align}

Integrating the $H_0'K'$ term by parts in $r$ leaves $H_0$ linear and undifferentiated, so it acts as a Lagrange multiplier.
Its variation gives the lapse constraint,
\begin{equation}
 2rFH_2'+[\lambda+2-6\eta b(1+F)]H_2+\mu (\sigma+6\eta)K
 -r(\beta+4F)K'-2r^2FK''=0.
 \label{eq:appC-lapse-constraint}
\end{equation}
The term $\dot H_1K'$ can be integrated by parts in time, leaving $H_1$ algebraic.
Its equation is the shift constraint,
\begin{equation}
 \lambda H_1+2r\dot H_2-2r^2\dot K'
 +\frac rF[b(1-3\eta b)-2F]\dot K=0.
 \label{eq:appC-shift-constraint}
\end{equation}

The lapse constraint determines how to choose the even master variable.
Its highest radial derivatives occur through $H_2'-rK''$, so we seek a combination of $H_2-rK'$ and $K$ of the form
\begin{equation}
 u_+=2rF(H_2-rK')+a(r)K,
 \label{eq:even-variable-trial}
\end{equation}
where $a(r)$ is a background function to be determined.
The factor $2rF$ matches the derivative coefficient in the constraint and gives a unit coefficient for $u_+'$ after substitution.
Eliminating $H_2$ from Eq.~\eqref{eq:appC-lapse-constraint} using Eq.~\eqref{eq:even-variable-trial} cancels $K''$ and gives
\begin{equation}
 0=u_+'+\frac{\lambda-12\eta bF}{2rF}u_+
 +\big\{r[\mu+3b(1-\eta b)]-a\big\}K'
 +\left[\mu(\sigma+6\eta)-a'-\frac{\lambda-12\eta bF}{2rF}a\right]K.
 \label{eq:even-variable-trial-constraint}
\end{equation}
Requiring this equation to determine $K$ algebraically fixes the remaining function by cancellation of the $K'$ coefficient:
\begin{equation}
 a(r)=r\big[\mu+3b(1-\eta b)\big]
     =r(\lambda-2)+\frac{6M}{(1+2M\alpha^2/r^3)^2}.
 \label{eq:even-variable-coefficient}
\end{equation}
The second equality uses the background solution and shows that the resulting master variable is exactly the explicit definition in Eq.~\eqref{eq:even-variable}.
For this choice of $a(r)$, the remaining coefficient of $K$ becomes
\begin{equation}
 \mu(\sigma+6\eta)-a'-\frac{\lambda-12\eta bF}{2rF}a
 =-\frac{\lambda E}{2F},
 \label{eq:even-variable-K-coefficient}
\end{equation}
The lapse constraint therefore reduces to
\begin{equation}
 \lambda E K=2Fu_+'+\frac{\lambda-12\eta bF}{r}u_+,
 \qquad E=\mu(1-6\eta F)+3b(1-\eta b),
 \label{eq:even-master-lapse-app}
\end{equation}
Here $E$ is the same coefficient as in Eq.~\eqref{eq:even-E-body}, and the constraint is precisely Eq.~\eqref{eq:even-K}.
Within the ansatz~\eqref{eq:even-variable-trial}, the constraint therefore fixes the relative coefficients in $u_+$, while its overall normalization remains a choice.
With the same variable, the shift constraint takes the form
\begin{equation}
 \lambda F H_1=\lambda r\dot K-\dot u_+.
 \label{eq:even-shift-app}
\end{equation}
After Fourier decomposition, this is the reconstruction relation~\eqref{eq:even-shift-body}.
We now use the two constraints to reduce the quadratic action to $u_+$ alone.
After expressing $H_2$ through $u_+$ and integrating the $\dot H_1$ term by parts, the terms containing $H_1$ are
\begin{equation}
 \frac1{(1-\eta b)^2}\left[\frac\lambda2H_1^2+\frac{H_1}{F}(\dot u_+-\lambda r\dot K)\right].
 \label{eq:even-shift-density-body}
\end{equation}
Substituting Eq.~\eqref{eq:even-shift-app} and integrating by parts in $r$ cancels the $\dot K^2$ terms, leaving the kinetic density
\begin{equation}
 \frac{r\dot u_+\dot K-\dot u_+^2/\lambda}{2F^2(1-\eta b)^2}.
 \label{eq:even-kinetic-body}
\end{equation}
In the spatial terms, the coefficient of $(K')^2$ vanishes by the background identity
\begin{equation}
 1-3\eta b(1+F)-\beta+F(1-6\eta b)=0.
 \label{eq:even-gradient-cancellation-body}
\end{equation}
The terms linear in $K'$ can then be integrated by parts.
The part of the radial Lagrangian density containing $H_0$ is
\begin{equation}
 \mathcal L_{H_0}=\frac{H_0}{4F(1-\eta b)^2}
 \left[\lambda E K-2Fu_+'-\frac{\lambda-12\eta bF}{r}u_+\right].
 \label{eq:even-lapse-multiplier-density}
\end{equation}
The coefficient of $H_0K$ is $\lambda E/(4F(1-\eta b)^2)$, which is nonzero for $r>r_+$ and $l\ge2$.
Thus the $H_0$ equation fixes $K$ algebraically through Eq.~\eqref{eq:even-master-lapse-app}.
Before imposing this constraint in the action, variation with respect to $K$ determines $H_0$.
Using the constraint in that equation and Fourier decomposing in time gives the reconstruction formula~\eqref{eq:even-lapse-elimination} in Sec.~\ref{sec:polar}.
Eliminating this constrained pair and integrating the mixed term $\dot u_+\dot u_+'$ by parts gives the reduced action
\begin{equation}
 \mathcal S^{(2)}_+=\int\dd t\,\dd r\,
 \big[T_+\dot u_+^2-P_+(u_+')^2-U_+u_+^2\big],
 \label{eq:even-action}
\end{equation}
with the coefficients $T_+$, $P_+$, and $U_+$ given in Eqs.~\eqref{eq:even-weights-body} and~\eqref{eq:even-energy-weight-body}.
Variation with respect to $u_+$ yields
\begin{equation}
 T_+\ddot u_+-(P_+u_+')'+U_+u_+=0,
 \label{eq:even-evolution-app}
\end{equation}
whose Fourier transform agrees with Eq.~\eqref{eq:even-evolution-body}.
The action reduction therefore reproduces both radial master equations obtained by direct elimination in Sec.~\ref{sec:masters}.
The subsequent transformations to $\Psi_\pm$ and the common effective tortoise coordinate, carried out there, give the standard wave equations and their effective potentials.

\clearpage
\section{Explicit expressions for the effective potentials}
\label{app:rational-potentials}
This appendix gives the odd- and even-parity effective potentials as rational functions of the background quantities.
These expressions can be checked using the publicly available Mathematica notebooks~\cite{regular-bh-qnm-code}.
With $F=1-2Mr^2/(r^3+2M\alpha^2)$, $\lambda=l(l+1)$, and $\mu=\lambda-2$, we use
\begingroup\setlength{\jot}{1pt}
\begin{equation}
 \begin{aligned}
 \eta&\equiv\frac{\alpha^2}{r^2},&\qquad
 k_1&=1+6\eta(\lambda-1)-36\eta^2F(\lambda-3+F),\\[4pt]
 \gamma&=1+6\eta(\lambda-1-F),&
 E&=\mu (1-6\eta F)+3(1-F)\bigl[1-\eta(1-F)\bigr].
 \end{aligned}
 \label{eq:rational-potential-factors}
\end{equation}
\endgroup
The functions $k_1$, $\gamma$, and $E$ coincide with those in Sec.~\ref{sec:masters}.
Evaluating the radial derivatives in Eqs.~\eqref{eq:odd-potential} and~\eqref{eq:even-potential} yields the following expressions.

\par\medskip\noindent\textbf{Odd-parity potential.}\par\nobreak
\begingroup
\setlength{\jot}{1pt}
\setlength{\abovedisplayskip}{5pt}
\setlength{\belowdisplayskip}{5pt}
\setlength{\abovedisplayshortskip}{4pt}
\setlength{\belowdisplayshortskip}{5pt}
\allowdisplaybreaks[1]
\begin{equation}
\begin{aligned}
&V_-(r)=\frac{F}{r^2}\Biggl\{\mu \gamma +\frac{\gamma}{k_1} \Bigl[3 F -1 + 6 \eta \bigl(4 F^2+6 F \lambda -17 F-\lambda +3\bigr) + 9 \eta^2 \bigl(3 F^3 +6 F^2 \lambda -19 F^2 +4 F \lambda ^2 -24 F \lambda  \\
 &\quad{}+37 F +2 \lambda -5\bigr)\Bigr] +\frac{3 \eta}{2 k_1} \Bigl[15 F^2 -8 F \lambda -2 F +2 \lambda -1 + 6 (F-1)^2 \eta (7 F-\lambda ) + 9 (F-1)^3 (3 F-1) \eta^2\Bigr]  \\
 &\quad{}+\frac{27 F \eta^2}{4 k_1 \gamma} \Bigl[2\mu+3(1-F)\bigl[1-\eta(1-F)\bigr]\Bigr]^2 +\frac{3 \gamma \eta}{k_1^2} \Bigl[ -((8 F-1) (\lambda -1)) + 6 \eta \bigl(36 F^3 +25 F^2 \lambda -100 F^2  \\
 &\quad{}-4 F \lambda ^2 +5 F \lambda +21 F -1\bigr) + 18 \eta^2 \bigl(36 F^4 +46 F^3 \lambda -182 F^3 +20 F^2 \lambda ^2 -145 F^2 \lambda +283 F^2 -4 F \lambda ^2 +36 F \lambda  \\
 &\quad{}-76 F -\lambda +3\bigr) + 27 (F-1)^2 \eta^3 \bigl(16 F^3 +23 F^2 \lambda -73 F^2 +8 F \lambda ^2 -48 F \lambda +76 F +\lambda -3\bigr)\Bigr] +\frac{9 F \eta^2}{k_1^2} \Bigl[2\mu \\
 &\quad{}+3(1-F)\bigl[1-\eta(1-F)\bigr]\Bigr] \times\Bigl[\lambda -1 -3 \eta\bigl[4 F(\lambda-3+F) -(1-F)(1-3 \eta(1-F))(\lambda-3+2 F)\bigr]\Bigr]  \\
 &\quad{}+\frac{63 F \gamma \eta^2}{k_1^3} \Bigl[\lambda -1 -3 \eta\bigl[4 F(\lambda-3+F) -(1-F)(1-3 \eta(1-F))(\lambda-3+2 F)\bigr]\Bigr]^2 \Biggr\}.
\end{aligned}
\label{eq:odd-potential-rational}
\end{equation}
\endgroup

\par\medskip\noindent\textbf{Even-parity potential.}\par\nobreak
\begingroup
\setlength{\jot}{1pt}
\setlength{\abovedisplayskip}{5pt}
\setlength{\belowdisplayskip}{5pt}
\setlength{\abovedisplayshortskip}{4pt}
\setlength{\belowdisplayshortskip}{5pt}
\allowdisplaybreaks[1]
\begin{equation}
\begin{aligned}
&V_+(r)=\frac{F}{r^2}\Biggl\{\frac{3\eta \gamma(1-F)}{k_1} \Bigl[5 F-1+3 \eta(1-F)^2\Bigr] +\frac{3 \gamma}{E k_1} \Bigl[(F-1) (3 F-1) + 2 \eta \bigl(21 F^3 +15 F^2 \lambda -77 F^2 -10 F \lambda +51 F +\lambda  \\
 &\quad{}-7\bigr) + 3 (F-1) \eta^2 \bigl(25 F^3 +16 F^2 \lambda -91 F^2 -28 F \lambda +99 F +4 \lambda -17\bigr) + 18 (F-1)^4 \eta^3 (2 F+\lambda -3)\Bigr] +\frac{18 F \gamma}{E^2 k_1} \Bigl[2 \eta\mu \bigl(3 F \\
 &\quad{}-1+3 \eta(1-F)^2\bigr) -(1-F)\bigl[1-\eta(1-F)\bigr]\bigl[1-6 \eta(1-F)\bigr]\Bigr]^2 +\frac{3 \eta}{2 k_1} \Bigl[ -15 F^2 +8 F \lambda +2 F -2 \lambda +1 - 6 (F-1) \eta \bigl(F^2 \\
 &\quad{}+3 F \lambda -9 F+\lambda \bigr) + 9 (F-1)^3 (F+1) \eta^2\Bigr] +\frac{1}{2 E k_1} \Bigl[2 \mu \lambda - 3 \eta \bigl(72 F^3 -44 F^2 \lambda -68 F^2 -5 F \lambda ^2 +58 F \lambda -5 \lambda ^3 +21 \lambda ^2  \\
 &\quad{}-26 \lambda -4\bigr) + 9 \eta^2 \bigl(60 F^4 -184 F^3 \lambda +180 F^3 +81 F^2 \lambda ^2 -22 F^2 \lambda -76 F^2 +14 F \lambda ^3 -118 F \lambda ^2 +148 F \lambda -20 F +2 \lambda ^4  \\
 &\quad{}-16 \lambda ^3 +53 \lambda ^2 -46 \lambda -16\bigr) - 54 \eta^3 \bigl(10 F^5 +8 F^4 \lambda -42 F^4 -13 F^3 \lambda ^2 -14 F^3 \lambda +84 F^3 +3 F^2 \lambda ^3 +33 F^2 \lambda ^2 -42 F^2 \lambda  \\
 &\quad{}-28 F^2 +2 F \lambda ^4 -8 F \lambda ^3 -27 F \lambda ^2 +54 F \lambda -14 F -3 \lambda ^3 +15 \lambda ^2 -6 \lambda -10\bigr) - 648 (F-1)^2 \eta^4 \bigl(2 F^4 -3 F^3 \lambda +F^3 +F^2 \lambda  \\
 &\quad{}+F^2 +2 F \lambda ^2 -5 F \lambda +3 F -\lambda +1\bigr)\Bigr] -\frac{9 F \eta^2}{4 k_1 \gamma} \Bigl[2\mu+3(1-F)\bigl[1-\eta(1-F)\bigr]\Bigr]^2 -\frac{3 \gamma \eta}{k_1^2} \Bigl[ -((4 F-1) (\lambda -1)) + 6 \eta \bigl(24 F^3  \\
 &\quad{}+17 F^2 \lambda -68 F^2 -7 F \lambda +25 F -1\bigr) + 18 (F-1)^2 \eta^2 \bigl(20 F^2+10 F \lambda -34 F-\lambda +3\bigr) + 27 (F-1)^3 \eta^3 \bigl(8 F^2+3 F \lambda -13 F \\
 &\quad{}-\lambda +3\bigr)\Bigr] +\frac{9 F \eta^2}{k_1^2} \Bigl[2\mu+3(1-F)\bigl[1-\eta(1-F)\bigr]\Bigr] \times\Bigl[\lambda -1 -3 \eta\bigl[4 F(\lambda-3+F) -(1-F)(1-3 \eta(1-F))(\lambda-3+2 F)\bigr]\Bigr]  \\
 &\quad{}-\frac{45 F \gamma \eta^2}{k_1^3} \Bigl[\lambda -1 -3 \eta\bigl[4 F(\lambda-3+F) -(1-F)(1-3 \eta(1-F))(\lambda-3+2 F)\bigr]\Bigr]^2 \Biggr\}.
\end{aligned}
\label{eq:even-potential-rational}
\end{equation}
\endgroup


\begin{thebibliography}{99}
\interlinepenalty=10000
\bibitem{hayward} S. A. Hayward, Formation and evaporation of nonsingular black holes, \href{https://doi.org/10.1103/PhysRevLett.96.031103}{Phys. Rev. Lett. \textbf{96}, 031103 (2006)}.
\bibitem{almasi2025} A. Almasi, A. Moradpouri, and M. Shahbazi, Regular black holes and complete monotonicity, \href{https://doi.org/10.1007/JHEP09(2025)208}{J. High Energy Phys. 09 (2025) 208}.
\bibitem{cadoni2026} M. Cadoni, L. Herres, L. Modesto, L. Orlando, and M. Pitzalis, Eikonal, nonlocality and regular black holes, \href{https://doi.org/10.1007/JHEP11(2026)035}{J. High Energy Phys. 11 (2026) 035}.
\bibitem{ayon-beato-garcia1998} E. Ay\'on-Beato and A. Garc\'ia, Regular black hole in general relativity coupled to nonlinear electrodynamics, \href{https://doi.org/10.1103/PhysRevLett.80.5056}{Phys. Rev. Lett. \textbf{80}, 5056 (1998)}.
\bibitem{defelice-ned2025} A. De Felice and S. Tsujikawa, Instability of Nonsingular Black Holes in Nonlinear Electrodynamics, \href{https://doi.org/10.1103/PhysRevLett.134.081401}{Phys. Rev. Lett. \textbf{134}, 081401 (2025)}.
\bibitem{bokulic2026} A. Bokuli\'c, T. Juri\'c, L. K. Peji\'c, F. Po\v{z}ar, and I. Smoli\'c, Constraints on regular black holes with nonminimally coupled electromagnetic fields, \href{https://doi.org/10.1007/JHEP11(2026)145}{J. High Energy Phys. 11 (2026) 145}.
\bibitem{bueno-pure2025} P. Bueno, P. A. Cano, and R. A. Hennigar, Regular black holes from pure gravity, \href{https://doi.org/10.1016/j.physletb.2025.139260}{Phys. Lett. B \textbf{861}, 139260 (2025)}.
\bibitem{aguayo2025} M. Aguayo, L. Gajardo, N. Grandi, J. Moreno, J. Oliva, and M. Reyes, Holographic explorations of regular black holes in pure gravity, \href{https://doi.org/10.1007/JHEP09(2025)030}{J. High Energy Phys. 09 (2025) 030}.
\bibitem{hennigar2025} R. A. Hennigar, D. Kubiz\v{n}\'ak, S. Murk, and I. Soranidis, Thermodynamics of regular black holes in anti-de Sitter space, \href{https://doi.org/10.1007/JHEP11(2025)121}{J. High Energy Phys. 11 (2025) 121}.
\bibitem{bueno-formation2025} P. Bueno, P. A. Cano, R. A. Hennigar, and \'A. J. Murcia, Dynamical formation of regular black holes, \href{https://doi.org/10.1103/PhysRevLett.134.181401}{Phys. Rev. Lett. \textbf{134}, 181401 (2025)}.
\bibitem{boyanov2026} V. Boyanov and R. Carballo-Rubio, Regular Vaidya Solutions of Effective Gravitational Theories, \href{https://doi.org/10.1103/3ng1-y6vs}{Phys. Rev. Lett. \textbf{136}, 171403 (2026)}.
\bibitem{bueno-four2026} P. Bueno, P. A. Cano, R. A. Hennigar, and \'A. J. Murcia, Regular black hole formation in four-dimensional nonpolynomial gravities, \href{https://doi.org/10.1103/8f3j-zcxh}{Phys. Rev. D \textbf{113}, 024019 (2026)}.
\bibitem{bcr} J. Borissova and R. Carballo-Rubio, Regular black holes from pure gravity in four dimensions, \href{https://doi.org/10.1103/6x2z-qbkh}{Phys. Rev. D \textbf{113}, 124004 (2026)}.
\bibitem{chandrasekhar-detweiler} S. Chandrasekhar and S. Detweiler, The quasi-normal modes of the Schwarzschild black hole, \href{https://doi.org/10.1098/rspa.1975.0112}{Proc. R. Soc. Lond. A \textbf{344}, 441 (1975)}.
\bibitem{berti-spectroscopy2006} E. Berti, V. Cardoso, and C. M. Will, Gravitational-wave spectroscopy of massive black holes with the space interferometer LISA, \href{https://doi.org/10.1103/PhysRevD.73.064030}{Phys. Rev. D \textbf{73}, 064030 (2006)}.
\bibitem{lvk2026} A. G. Abac et al. (LIGO Scientific, Virgo, and KAGRA Collaborations), Black Hole Spectroscopy and Tests of General Relativity with GW250114, \href{https://doi.org/10.1103/6c61-fm1n}{Phys. Rev. Lett. \textbf{136}, 041403 (2026)}.
\bibitem{franchini2026} N. Franchini, Quasinormal Modes Ratios as Agnostic Test of General Relativity, \href{https://doi.org/10.1103/cm6z-43t3}{Phys. Rev. Lett. \textbf{136}, 221401 (2026)}.
\bibitem{dyer2026} R. Dyer and C. J. Moore, Quasinormal Mode Content of Binary Black Hole Ringdowns, \href{https://doi.org/10.1103/ptmd-rz1t}{Phys. Rev. Lett. \textbf{136}, 191403 (2026)}.
\bibitem{flachi-lemos2013} A. Flachi and J. P. S. Lemos, Quasinormal modes of regular black holes, \href{https://doi.org/10.1103/PhysRevD.87.024034}{Phys. Rev. D \textbf{87}, 024034 (2013)}.
\bibitem{konoplya-tower2024} R. A. Konoplya and A. Zhidenko, Infinite tower of higher-curvature corrections: Quasinormal modes and late-time behavior of $D$-dimensional regular black holes, \href{https://doi.org/10.1103/PhysRevD.109.104005}{Phys. Rev. D \textbf{109}, 104005 (2024)}.
\bibitem{konoplya-regular2026} R. A. Konoplya, Quasinormal modes of four-dimensional regular black holes in quasi-topological gravity: Overtones' outburst via WKB method, \href{https://doi.org/10.1016/j.physletb.2026.140386}{Phys. Lett. B \textbf{876}, 140386 (2026)}.
\bibitem{meng-zhang2023} K. Meng and S.-J. Zhang, Gravito-electromagnetic perturbations and QNMs of regular black holes, \href{https://doi.org/10.1088/1361-6382/acf3c6}{Class. Quantum Grav. \textbf{40}, 195024 (2023)}.
\bibitem{rw} T. Regge and J. A. Wheeler, Stability of a Schwarzschild singularity, \href{https://doi.org/10.1103/PhysRev.108.1063}{Phys. Rev. \textbf{108}, 1063 (1957)}.
\bibitem{zerilli} F. J. Zerilli, Effective potential for even-parity Regge--Wheeler gravitational perturbation equations, \href{https://doi.org/10.1103/PhysRevLett.24.737}{Phys. Rev. Lett. \textbf{24}, 737 (1970)}.
\bibitem{cano-ringing2022} P. A. Cano, K. Fransen, T. Hertog, and S. Maenaut, Gravitational ringing of rotating black holes in higher-derivative gravity, \href{https://doi.org/10.1103/PhysRevD.105.024064}{Phys. Rev. D \textbf{105}, 024064 (2022)}.
\bibitem{cano-david2025} P. A. Cano and M. David, Isospectrality in effective field theory extensions of general relativity, \href{https://doi.org/10.1103/PhysRevLett.134.191401}{Phys. Rev. Lett. \textbf{134}, 191401 (2025)}.
\bibitem{moreno-classification2023} J. Moreno and \'A. J. Murcia, Classification of generalized quasitopological gravities, \href{https://doi.org/10.1103/PhysRevD.108.044016}{Phys. Rev. D \textbf{108}, 044016 (2023)}.
\bibitem{lovelock1971} D. Lovelock, The Einstein tensor and its generalizations, \href{https://doi.org/10.1063/1.1665613}{J. Math. Phys. \textbf{12}, 498 (1971)}.
\bibitem{pad} T. Padmanabhan, Some aspects of field equations in generalized theories of gravity, \href{https://doi.org/10.1103/PhysRevD.84.124041}{Phys. Rev. D \textbf{84}, 124041 (2011)}.
\bibitem{mp} K. Martel and E. Poisson, Gravitational perturbations of the Schwarzschild spacetime: A practical covariant and gauge-invariant formalism, \href{https://doi.org/10.1103/PhysRevD.71.104003}{Phys. Rev. D \textbf{71}, 104003 (2005)}.
\bibitem{liu-fang2023} W. Liu, X. Fang, J. Jing, and A. Wang, Gauge invariant perturbations of general spherically symmetric spacetimes, \href{https://doi.org/10.1007/s11433-022-1956-4}{Sci. China Phys. Mech. Astron. \textbf{66}, 210411 (2023)}.
\bibitem{zhao-bardeen2024} Y. Zhao, W. Liu, C. Zhang, X. Fang, and J. Jing, Quasinormal modes and isospectrality of Bardeen (Anti-) de Sitter black holes, \href{https://doi.org/10.1088/1674-1137/ad1ed8}{Chin. Phys. C \textbf{48}, 035102 (2024)}.
\bibitem{pani} P. Pani, Advanced methods in black-hole perturbation theory, \href{https://doi.org/10.1142/S0217751X13400186}{Int. J. Mod. Phys. A \textbf{28}, 1340018 (2013)}.
\bibitem{defelice-suyama-tanaka} A. De Felice, T. Suyama, and T. Tanaka, Stability of Schwarzschild-like solutions in $f(R,G)$ gravity models, \href{https://doi.org/10.1103/PhysRevD.83.104035}{Phys. Rev. D \textbf{83}, 104035 (2011)}.
\bibitem{kms} T. Kobayashi, H. Motohashi, and T. Suyama, Black hole perturbation in the most general scalar-tensor theory with second-order field equations: The odd-parity sector, \href{https://doi.org/10.1103/PhysRevD.85.084025}{Phys. Rev. D \textbf{85}, 084025 (2012)}; \href{https://doi.org/10.1103/PhysRevD.96.109903}{\textbf{96}, 109903(E) (2017)}.
\bibitem{thompson-chen-whiting} J. E. Thompson, H. Chen, and B. F. Whiting, Gauge invariant perturbations of the Schwarzschild spacetime, \href{https://doi.org/10.1088/1361-6382/aa7f5b}{Class. Quantum Grav. \textbf{34}, 174001 (2017)}.
\bibitem{regular-bh-qnm-code} regular-bh-qnm, Mathematica notebooks, QNM data, and plotting routines, GitHub repository (2026), \url{https://github.com/PhysRevLett/regular-bh-qnm}.
\bibitem{mukohyama2025} S. Mukohyama, E. Seraille, K. Takahashi, and V. Yingcharoenrat, Effective field theory of perturbations on arbitrary black hole backgrounds with spacelike scalar profile, \href{https://doi.org/10.1007/JHEP10(2025)128}{J. High Energy Phys. 10 (2025) 128}.
\bibitem{boyce2025} W. L. Boyce and J. E. Santos, EFT corrections to charged black hole quasinormal modes, \href{https://doi.org/10.1007/JHEP12(2025)017}{J. High Energy Phys. 12 (2025) 017}.
\bibitem{herceg2025} N. Herceg, T. Juri\'c, A. N. Kumara, A. Samsarov, and I. Smoli\'c, Noncommutative quasinormal modes of Schwarzschild black hole, \href{https://doi.org/10.1007/JHEP05(2025)083}{J. High Energy Phys. 05 (2025) 083}.
\bibitem{bumblebee} H.-F. Liu, W. Liu, Y.-X. Liu, Q. Su, and D.-f. Zeng, Gravitational-bumblebee perturbations: exact decoupling and isospectrality, \href{https://doi.org/10.1007/JHEP08(2026)027}{J. High Energy Phys. 08 (2026) 027}.
\bibitem{rodriguez2026} M. J. Rodriguez and L. F. Temoche, Clines and the analytic structure of black hole perturbations, \href{https://doi.org/10.1007/JHEP03(2026)150}{J. High Energy Phys. 03 (2026) 150}.
\bibitem{leaver1985} E. W. Leaver, An analytic representation for the quasi-normal modes of Kerr black holes, \href{https://doi.org/10.1098/rspa.1985.0119}{Proc. R. Soc. Lond. A \textbf{402}, 285 (1985)}.
\bibitem{leaver1990} E. W. Leaver, Quasinormal modes of Reissner--Nordstr\"om black holes, \href{https://doi.org/10.1103/PhysRevD.41.2986}{Phys. Rev. D \textbf{41}, 2986 (1990)}.
\bibitem{lin-qian2017} K. Lin and W.-L. Qian, A matrix method for quasinormal modes: Schwarzschild black holes in asymptotically flat and (anti-) de Sitter spacetimes, \href{https://doi.org/10.1088/1361-6382/aa6643}{Class. Quantum Grav. \textbf{34}, 095004 (2017)}.
\bibitem{lin-qian2019} K. Lin and W.-L. Qian, The matrix method for black hole quasinormal modes, \href{https://doi.org/10.1088/1674-1137/43/3/035105}{Chin. Phys. C \textbf{43}, 035105 (2019)}.
\bibitem{motohashi2025} H. Motohashi, Resonant Excitation of Quasinormal Modes of Black Holes, \href{https://doi.org/10.1103/PhysRevLett.134.141401}{Phys. Rev. Lett. \textbf{134}, 141401 (2025)}.
\bibitem{yang2025} Y. Yang, E. Berti, and N. Franchini, Black Hole Quasinormal Mode Resonances, \href{https://doi.org/10.1103/hfv8-n444}{Phys. Rev. Lett. \textbf{135}, 201401 (2025)}.
\bibitem{oshita2025} N. Oshita, E. Berti, and V. Cardoso, Unstable Chords and Destructive Resonant Excitation of Black Hole Quasinormal Modes, \href{https://doi.org/10.1103/ht2n-vvvh}{Phys. Rev. Lett. \textbf{135}, 031401 (2025)}.
\bibitem{bourg2025} P. Bourg, R. Panosso Macedo, A. Spiers, B. Leather, B. Bonga, and A. Pound, Quadratic Quasinormal Mode Dependence on Linear Mode Parity, \href{https://doi.org/10.1103/PhysRevLett.134.061401}{Phys. Rev. Lett. \textbf{134}, 061401 (2025)}.
\bibitem{fransen2025} K. Fransen, D. Pere\~niguez, and J. Redondo-Yuste, Perturbations of plane waves and quadratic quasinormal modes on the lightring, \href{https://doi.org/10.1007/JHEP12(2025)148}{J. High Energy Phys. 12 (2025) 148}.
\bibitem{hintz-kn2026} P. Hintz, Perturbations of Kerr-Newman black holes: separation and mode stability, \href{https://arxiv.org/abs/2609.33661}{arXiv:2609.33661} [gr-qc] (2026).
\bibitem{destounis-kn2026} K. Destounis, V. Cardoso, and P. Hintz, The quasinormal modes of Kerr-Newman black holes: a separated approach, \href{https://arxiv.org/abs/2610.07142}{arXiv:2610.07142} [gr-qc] (2026).
\bibitem{motohashi-kn2026} H. Motohashi, Charge-regular formulation and radiative amplitudes of Kerr-Newman perturbations, \href{https://arxiv.org/abs/2610.10529}{arXiv:2610.10529} [gr-qc] (2026).
\bibitem{yoshida-kn2026} D. Yoshida, Separation of variables for coupled radiative perturbations of Kerr-Newman-de Sitter black holes, \href{https://arxiv.org/abs/2610.20500}{arXiv:2610.20500} [gr-qc] (2026).
\bibitem{zhao-kn2026} J.-K. Zhao, Exact algebraic separation of the gravitoelectromagnetic perturbations of Kerr-Newman-(anti-)de Sitter black holes, \href{https://arxiv.org/abs/2610.22274}{arXiv:2610.22274} [gr-qc] (2026).
\bibitem{gray-kn2026} F. Gray and H. Ovcharenko, Separability of coupled gravitational perturbations in Pleba\'nski--Demia\'nski spacetimes, \href{https://arxiv.org/abs/2611.18200}{arXiv:2611.18200} [gr-qc] (2026).
\end{thebibliography}
\end{document}